\documentclass[11pt,a4paper]{amsart}

\usepackage[T1]{fontenc}
\usepackage[utf8]{inputenc}
\usepackage{lmodern}
\usepackage{amsmath,amssymb,amsthm,mathtools}
\usepackage[margin=2.6cm]{geometry}
\usepackage{microtype}
\usepackage{booktabs}
\usepackage[shortlabels]{enumitem}
\usepackage{xcolor}
\usepackage{pgfplots}
\pgfplotsset{compat=1.16}
\usepackage[colorlinks=true,linkcolor=blue!55!black,citecolor=green!35!black,urlcolor=blue!55!black]{hyperref}
\usepackage[capitalise,nameinlink,noabbrev]{cleveref}

\setlist[enumerate]{leftmargin=2.2em,itemsep=2pt}
\setlist[itemize]{leftmargin=1.8em,itemsep=3pt}
\numberwithin{equation}{section}

\theoremstyle{plain}
\newtheorem{theorem}{Theorem}
\newtheorem{proposition}{Proposition}
\newtheorem{lemma}{Lemma}
\newtheorem{corollary}{Corollary}
\theoremstyle{definition}
\newtheorem{definition}{Definition}
\newtheorem{problem}{Open problem}
\theoremstyle{remark}
\newtheorem{remark}{Remark}
\crefname{problem}{Open problem}{Open problems}

\newcommand{\R}{\mathbb{R}}
\newcommand{\C}{\mathbb{C}}
\newcommand{\Z}{\mathbb{Z}}
\newcommand{\N}{\mathbb{N}}
\newcommand{\E}{\mathbb{E}}
\newcommand{\Prob}{\mathbb{P}}
\newcommand{\Ltwo}{L^2(\R)}
\newcommand{\ip}[2]{\langle #1,#2\rangle}
\newcommand{\norm}[1]{\lVert #1\rVert}
\newcommand{\abs}[1]{\lvert #1\rvert}
\newcommand{\sy}[2]{[#1,#2]}              
\newcommand{\dd}{\mathrm{d}}
\newcommand{\ii}{\mathrm{i}}
\newcommand{\e}{\mathrm{e}}
\newcommand{\tp}{^{\mathsf{T}}}
\newcommand{\Tr}{\operatorname{Tr}}
\newcommand{\tr}{\operatorname{tr}}
\newcommand{\adj}{\operatorname{adj}}
\newcommand{\diag}{\operatorname{diag}}
\newcommand{\dist}{\operatorname{dist}}
\newcommand{\Real}{\operatorname{Re}}
\newcommand{\Imag}{\operatorname{Im}}
\newcommand{\sinc}{\operatorname{sinc}}
\newcommand{\SL}{\mathrm{SL}(2,\R)}
\newcommand{\cD}{\mathcal{D}}             
\newcommand{\cZ}{\mathcal{Z}}             
\newcommand{\cX}{\mathcal{X}}             
\newcommand{\cF}{\mathcal{F}}
\newcommand{\cS}{\mathcal{S}}             
\newcommand{\Ham}{\mathsf{H}}             
\newcommand{\HS}{\mathrm{HS}}
\newcommand{\ON}{\mathrm{ON}}
\newcommand{\lat}{\mathrm{lat}}
\newcommand{\dft}{\Delta}                 
\newcommand{\vphi}{\varphi}
\newcommand{\vperp}{\varphi_{\perp}}
\newcommand{\GL}{\mathsf{E}_\varepsilon}  
\newcommand{\ind}{\mathbf 1}

\begin{document}

\title[A sharp Balian-Low theorem via Zak Vortices]{Orthogonality is free, lattices are not:\\ A sharp Balian-Low theorem via Zak Vortices}

\author{Eren Berk Kama}
\address{Department of Communication Systems, KTH Royal Institute of Technology, Stockholm, Sweden}
\email{ebkama@kth.se}


\begin{abstract}
Multicarrier systems transmit data on a lattice of time- and frequency-shifted copies of one pulse. A doubly dispersive channel spreads every pulse in delay and Doppler, and the pulses then interfere. We ask how much of this interference is due to the uncertainty principle, to the orthogonality of the pulses, and to the lattice. The answer depends on one number, the normalized spread $s$, which is $2\pi$ times the product of the rms delay and Doppler spreads. A single pulse loses at least the fraction $s/(1+s)$ of its energy if the scattering is Gaussian; this is known. We prove that orthogonality costs nothing extra to first order: for every $\delta>0$, there is an orthonormal basis in which every pulse loses at most $(1+\delta)s$. Lattice structure has a price. For every orthonormal basis that is periodic with respect to a lattice, with $N$ pulses per period, the average loss is at least $s\big(\tfrac12\log\tfrac1s-\log N-C\big)$ with a universal constant $C$, and one explicit pulse attains $s\big(\tfrac12\log\tfrac1s+C\big)$. This is a Balian-Low theorem with a sharp constant. The logarithm is the energy of a vortex that the lattice forces into the Zak transform. The geometry of the lattice only affects the next term, which we compute. Finally, we prove that a system with excess bandwidth and pulses of finite spread leaks at least the energy $s$ out of the signal space, where it is harmless. This explains why a few percent of excess bandwidth remove most of the price in our numerical results.
\end{abstract}

\maketitle

\section{Introduction}\label{sec:intro}

Most wireless systems transmit data on copies of one pulse that are shifted in time and in frequency. The shifts form a regular grid, that is, a lattice in the time-frequency plane. Orthogonal frequency-division multiplexing (OFDM) and its many variants are built in this way, and for good reasons. One pulse describes the whole system, and fast Fourier transforms implement the modulation and the demodulation.

A wireless channel does not respect this structure. Reflections delay the signal, and motion shifts its frequency. Pulses that were orthogonal when they left the transmitter are no longer orthogonal when they arrive, so the data symbols interfere with each other. A receiver that uses one complex coefficient per symbol cannot remove this interference. The result is a ceiling on the signal-to-interference ratio (SIR) that no increase in transmit power can lift.

How high can this ceiling be? Interference is unavoidable for three different reasons.
\begin{enumerate}[(1)]
\item \emph{Uncertainty.} No pulse is invariant to both delays and Doppler shifts. Even a single pulse loses energy.
\item \emph{Orthogonality.} The pulses must be orthogonal to each other, and together they should fill the signal space.
\item \emph{Lattice structure.} All pulses are shifted copies of one pulse, or of a few pulses.
\end{enumerate}
The usual view is that the second requirement is the expensive one. It is based on the Balian--Low theorem \cite{Battle1988,Daubechies1990,BenedettoHeilWalnut1995}, which is often summarized by saying that orthogonality and good time-frequency localization exclude each other. In this paper, we compute the price of each requirement separately, and we find that the usual view puts the blame in the wrong place. Orthogonality is free. The lattice is what we pay for, and the price can be determined exactly.

\subsection{Main results}\label{subsec:main}

We measure interference by the \emph{deficit} of a pulse, which is the average fraction of its energy that the channel moves out of the pulse. In a fully loaded orthonormal basis, a pulse with deficit $\dft$ has the SIR $(1-\dft)/\dft$ (\cref{prop:comm}). The channel enters our results through one number, the \emph{normalized spread} $s$. If the delay and the Doppler shift are uncorrelated with standard deviations $\sigma_\tau$ and $\sigma_\nu$, then $s=2\pi\sigma_\tau\sigma_\nu$. For example, $\sigma_\tau=1\,\mu$s and $\sigma_\nu=100$\,Hz give $s=6.3\cdot10^{-4}$. Wireless channels are underspread, which means that $s$ is small, and our main interest is in the behavior for small $s$.

\begin{table}[t]
\centering
\caption{The price of the three requirements, and the effect of excess bandwidth. The normalized spread $s$ is small, and $C$ is a universal constant.}\label{tab:summary}
\small
\begin{tabular}{@{}lll@{}}
\toprule
Requirement & Smallest possible deficit & Reference\\
\midrule
One pulse, no other constraint & $\dfrac{s}{1+s}$ \ (Gaussian law) & \cite{CavesWodkiewicz2004,Jung2006}, \cref{prop:benchmark}\\[8pt]
Orthonormal basis & between $\dfrac{s}{1+s}$ and $s$ & \cref{thm:bourgain}\\[8pt]
Orthonormal basis with a lattice & $s\left(\tfrac12\log\tfrac1s+O(1)\right)$ & \cref{thm:price}\\[6pt]
\quad with $N$ pulses per period & at least $s\left(\tfrac12\log\tfrac1s-\log N-C\right)$ & \cref{thm:price}\\[6pt]
Rectangular pulse, no cyclic prefix & $\big(\tfrac{9}{2\pi}\big)^{1/3}s^{2/3}\,(1+o(1))$ & \cref{prop:rect}\\[4pt]
\midrule
Lattice with $6.5\%$ excess bandwidth & $s+0.73\,s$ \ (harmless $+$ interference) & \cref{sec:excess}, numerical\\
\bottomrule
\end{tabular}
\end{table}

\Cref{tab:summary} contains the price list. Our main results are the following.
\begin{itemize}
\item \emph{Orthogonality is free} (\cref{thm:bourgain}). For every $\delta>0$, there is an orthonormal basis in which every pulse has deficit at most $(1+\delta)s$. A single pulse with no constraint at all cannot do better than $s/(1+s)$. The basis comes from a remarkable construction by Bourgain \cite{Bourgain1988}, and it has no lattice structure.

\item \emph{Lattice structure has a sharp price} (\cref{thm:price}). Consider any orthonormal basis that is periodic with respect to some lattice, and let $N$ be the number of different pulses per period. The average deficit is at least $s(\frac12\log\frac1s-\log N-C)$, whatever the lattice and the pulses are. One explicit pulse, the Zak-normalized Gaussian, attains $s(\frac12\log\frac1s+C)$. For any fixed number of pulses, the price of the lattice is therefore the factor $\frac12\log\frac1s$, and the constant $\frac12$ cannot be improved. A design that avoids the logarithm needs at least of the order of $1/\sqrt s$ different pulses. \Cref{cor:BLT} states the result without reference to a channel, as a Balian--Low theorem with a sharp constant.

\item \emph{The geometry of the lattice is secondary} (\cref{thm:geometry}). Hexagonal lattices have been proposed to make multicarrier systems more robust to dispersion \cite{StrohmerBeaver2003}. For the Zak-normalized Gaussian, we compute the next term of the deficit in closed form. The hexagonal lattice is indeed the best one, but it improves the deficit by only $0.011\,s$ compared with a square lattice that is matched to the channel.

\item \emph{Excess bandwidth is the remedy} (\cref{thm:leakage}). If the pulses do not fill the whole signal space, then part of the lost energy leaves the space that the receiver looks at, and it causes no interference. We prove that this part is at least $s$ per pulse, on average and to first order, for every lattice-structured orthonormal system of pulses with finite time and frequency spread. This holds regardless of how small the excess bandwidth is. This gives a simple explanation of the Balian--Low theorem: when there is no excess bandwidth, the energy $s$ has nowhere to go. Numerically, an excess bandwidth of $6\%$ reduces the interference by a factor seven when $s=10^{-4}$.
\end{itemize}

These results hold for Gaussian scattering functions and, with other constants, for all scattering functions with a density and finite fourth moments (\cref{lem:domination}).

\subsection{Where the logarithm comes from}\label{subsec:mechanism}

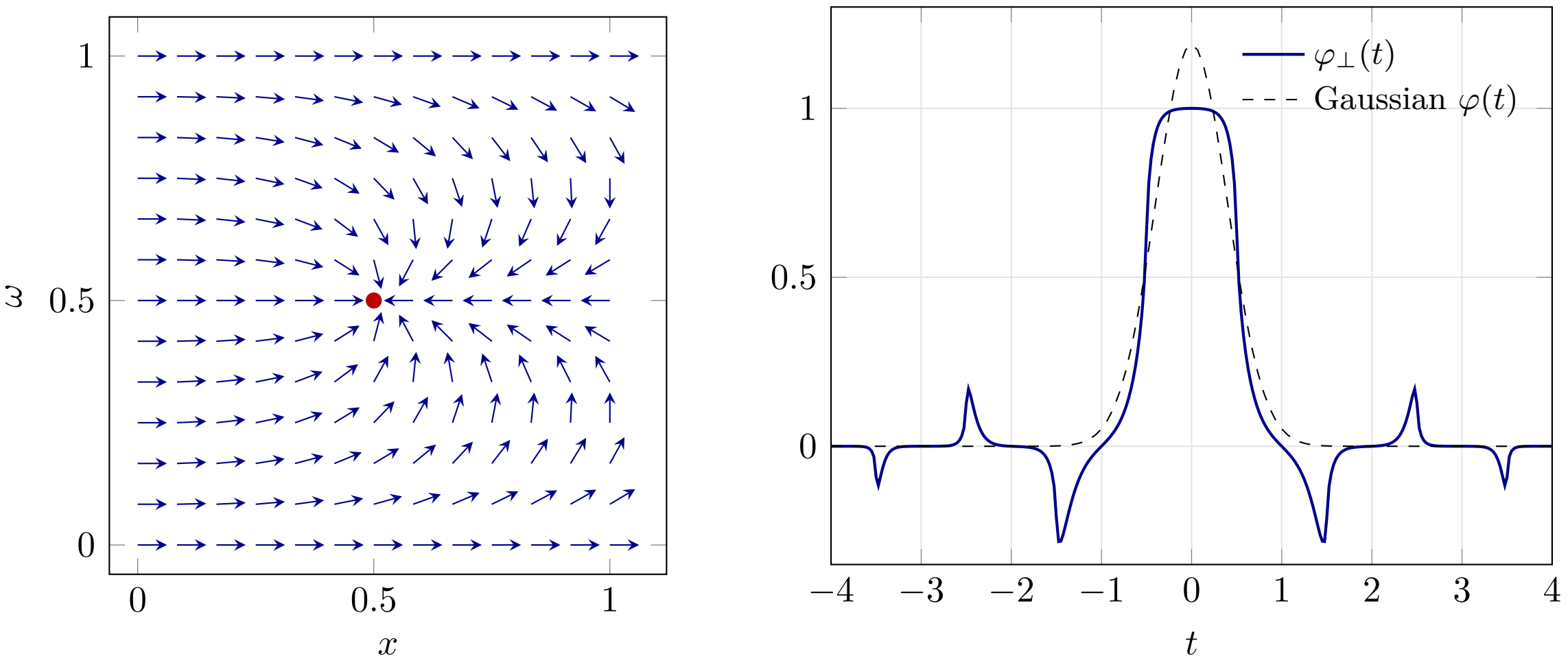
\begin{figure}[t]
\centering
\begin{minipage}[t]{0.44\textwidth}
\centering
\begin{tikzpicture}
\begin{axis}[width=\textwidth,height=\textwidth,xmin=-0.06,xmax=1.12,ymin=-0.06,ymax=1.08,
 xlabel={$x$},ylabel={$\omega$},xtick={0,0.5,1},ytick={0,0.5,1},axis lines=box,tick style={black!60},
 label style={font=\small},tick label style={font=\small}]
\addplot[quiver={u=0.062*\thisrowno{2},v=0.062*\thisrowno{3}},-stealth,blue!55!black] table {
0.0000 0.0000 1.0000 0.0000
0.0000 0.0833 1.0000 -0.0000
0.0000 0.1667 1.0000 0.0000
0.0000 0.2500 1.0000 0.0000
0.0000 0.3333 1.0000 -0.0000
0.0000 0.4167 1.0000 0.0000
0.0000 0.5000 1.0000 -0.0000
0.0000 0.5833 1.0000 -0.0000
0.0000 0.6667 1.0000 0.0000
0.0000 0.7500 1.0000 -0.0000
0.0000 0.8333 1.0000 -0.0000
0.0000 0.9167 1.0000 0.0000
0.0000 1.0000 1.0000 0.0000
0.0833 0.0000 1.0000 0.0000
0.0833 0.0833 0.9998 0.0218
0.0833 0.1667 0.9992 0.0391
0.0833 0.2500 0.9989 0.0473
0.0833 0.3333 0.9991 0.0431
0.0833 0.4167 0.9997 0.0259
0.0833 0.5000 1.0000 0.0000
0.0833 0.5833 0.9997 -0.0259
0.0833 0.6667 0.9991 -0.0431
0.0833 0.7500 0.9989 -0.0473
0.0833 0.8333 0.9992 -0.0391
0.0833 0.9167 0.9998 -0.0218
0.0833 1.0000 1.0000 -0.0000
0.1667 0.0000 1.0000 0.0000
0.1667 0.0833 0.9988 0.0482
0.1667 0.1667 0.9962 0.0872
0.1667 0.2500 0.9942 0.1074
0.1667 0.3333 0.9950 0.0999
0.1667 0.4167 0.9981 0.0612
0.1667 0.5000 1.0000 0.0000
0.1667 0.5833 0.9981 -0.0612
0.1667 0.6667 0.9950 -0.0999
0.1667 0.7500 0.9942 -0.1074
0.1667 0.8333 0.9962 -0.0872
0.1667 0.9167 0.9988 -0.0482
0.1667 1.0000 1.0000 -0.0000
0.2500 0.0000 1.0000 0.0000
0.2500 0.0833 0.9965 0.0835
0.2500 0.1667 0.9881 0.1536
0.2500 0.2500 0.9808 0.1951
0.2500 0.3333 0.9819 0.1896
0.2500 0.4167 0.9926 0.1214
0.2500 0.5000 1.0000 0.0000
0.2500 0.5833 0.9926 -0.1214
0.2500 0.6667 0.9819 -0.1896
0.2500 0.7500 0.9808 -0.1951
0.2500 0.8333 0.9881 -0.1536
0.2500 0.9167 0.9965 -0.0835
0.2500 1.0000 1.0000 -0.0000
0.3333 0.0000 1.0000 0.0000
0.3333 0.0833 0.9914 0.1311
0.3333 0.1667 0.9692 0.2464
0.3333 0.2500 0.9451 0.3267
0.3333 0.3333 0.9397 0.3420
0.3333 0.4167 0.9702 0.2421
0.3333 0.5000 1.0000 0.0000
0.3333 0.5833 0.9702 -0.2421
0.3333 0.6667 0.9397 -0.3420
0.3333 0.7500 0.9451 -0.3267
0.3333 0.8333 0.9692 -0.2464
0.3333 0.9167 0.9914 -0.1311
0.3333 1.0000 1.0000 -0.0000
0.4167 0.0000 1.0000 0.0000
0.4167 0.0833 0.9816 0.1911
0.4167 0.1667 0.9305 0.3664
0.4167 0.2500 0.8614 0.5079
0.4167 0.3333 0.8091 0.5876
0.4167 0.4167 0.8549 0.5188
0.4167 0.5000 1.0000 0.0000
0.4167 0.5833 0.8549 -0.5188
0.4167 0.6667 0.8091 -0.5876
0.4167 0.7500 0.8614 -0.5079
0.4167 0.8333 0.9305 -0.3664
0.4167 0.9167 0.9816 -0.1911
0.4167 1.0000 1.0000 -0.0000
0.5000 0.0000 1.0000 0.0000
0.5000 0.0833 0.9659 0.2588
0.5000 0.1667 0.8660 0.5000
0.5000 0.2500 0.7071 0.7071
0.5000 0.3333 0.5000 0.8660
0.5000 0.4167 0.2588 0.9659
0.5000 0.5833 0.2588 -0.9659
0.5000 0.6667 0.5000 -0.8660
0.5000 0.7500 0.7071 -0.7071
0.5000 0.8333 0.8660 -0.5000
0.5000 0.9167 0.9659 -0.2588
0.5000 1.0000 1.0000 -0.0000
0.5833 0.0000 1.0000 0.0000
0.5833 0.0833 0.9456 0.3253
0.5833 0.1667 0.7825 0.6226
0.5833 0.2500 0.5079 0.8614
0.5833 0.3333 0.1043 0.9945
0.5833 0.4167 -0.4810 0.8767
0.5833 0.5000 -1.0000 0.0000
0.5833 0.5833 -0.4810 -0.8767
0.5833 0.6667 0.1043 -0.9945
0.5833 0.7500 0.5079 -0.8614
0.5833 0.8333 0.7825 -0.6226
0.5833 0.9167 0.9456 -0.3253
0.5833 1.0000 1.0000 -0.0000
0.6667 0.0000 1.0000 0.0000
0.6667 0.0833 0.9241 0.3822
0.6667 0.1667 0.6980 0.7161
0.6667 0.2500 0.3267 0.9451
0.6667 0.3333 -0.1736 0.9848
0.6667 0.4167 -0.7192 0.6948
0.6667 0.5000 -1.0000 0.0000
0.6667 0.5833 -0.7192 -0.6948
0.6667 0.6667 -0.1736 -0.9848
0.6667 0.7500 0.3267 -0.9451
0.6667 0.8333 0.6980 -0.7161
0.6667 0.9167 0.9241 -0.3822
0.6667 1.0000 1.0000 -0.0000
0.7500 0.0000 1.0000 0.0000
0.7500 0.0833 0.9047 0.4260
0.7500 0.1667 0.6271 0.7789
0.7500 0.2500 0.1951 0.9808
0.7500 0.3333 -0.3267 0.9451
0.7500 0.4167 -0.7989 0.6015
0.7500 0.5000 -1.0000 0.0000
0.7500 0.5833 -0.7989 -0.6015
0.7500 0.6667 -0.3267 -0.9451
0.7500 0.7500 0.1951 -0.9808
0.7500 0.8333 0.6271 -0.7789
0.7500 0.9167 0.9047 -0.4260
0.7500 1.0000 1.0000 -0.0000
0.8333 0.0000 1.0000 0.0000
0.8333 0.0833 0.8891 0.4577
0.8333 0.1667 0.5736 0.8192
0.8333 0.2500 0.1074 0.9942
0.8333 0.3333 -0.4110 0.9117
0.8333 0.4167 -0.8338 0.5521
0.8333 0.5000 -1.0000 0.0000
0.8333 0.5833 -0.8338 -0.5521
0.8333 0.6667 -0.4110 -0.9117
0.8333 0.7500 0.1074 -0.9942
0.8333 0.8333 0.5736 -0.8192
0.8333 0.9167 0.8891 -0.4577
0.8333 1.0000 1.0000 -0.0000
0.9167 0.0000 1.0000 0.0000
0.9167 0.0833 0.8767 0.4810
0.9167 0.1667 0.5334 0.8458
0.9167 0.2500 0.0473 0.9989
0.9167 0.3333 -0.4622 0.8868
0.9167 0.4167 -0.8528 0.5222
0.9167 0.5000 -1.0000 0.0000
0.9167 0.5833 -0.8528 -0.5222
0.9167 0.6667 -0.4622 -0.8868
0.9167 0.7500 0.0473 -0.9989
0.9167 0.8333 0.5334 -0.8458
0.9167 0.9167 0.8767 -0.4810
0.9167 1.0000 1.0000 -0.0000
1.0000 0.0000 1.0000 0.0000
1.0000 0.0833 0.8660 0.5000
1.0000 0.1667 0.5000 0.8660
1.0000 0.2500 0.0000 1.0000
1.0000 0.3333 -0.5000 0.8660
1.0000 0.4167 -0.8660 0.5000
1.0000 0.5000 -1.0000 0.0000
1.0000 0.5833 -0.8660 -0.5000
1.0000 0.6667 -0.5000 -0.8660
1.0000 0.7500 -0.0000 -1.0000
1.0000 0.8333 0.5000 -0.8660
1.0000 0.9167 0.8660 -0.5000
1.0000 1.0000 1.0000 -0.0000
};
\addplot[only marks,mark=*,mark size=2pt,red!75!black] coordinates {(0.5,0.5)};
\end{axis}
\end{tikzpicture}\\[2pt]
{\small (a) Phase of the Zak transform on the unit cell}
\end{minipage}\hfill
\begin{minipage}[t]{0.54\textwidth}
\centering
\begin{tikzpicture}
\begin{axis}[width=\textwidth,height=0.815\textwidth,xmin=-4,xmax=4,ymin=-0.35,ymax=1.3,
 xlabel={$t$},xtick={-4,-3,-2,-1,0,1,2,3,4},ytick={0,0.5,1},grid=major,grid style={gray!20},
 label style={font=\small},tick label style={font=\small},
 legend style={font=\footnotesize,draw=none,fill=none,at={(0.98,0.97)},anchor=north east},legend cell align=left]
\addplot[blue!55!black,thick] coordinates {(-5.000,-0.0000) (-4.975,0.0000) (-4.950,0.0000) (-4.925,0.0000) (-4.900,0.0000) (-4.875,0.0000) (-4.850,0.0000) (-4.825,0.0000) (-4.800,0.0000) (-4.775,0.0000) (-4.750,0.0000) (-4.725,0.0000) (-4.700,0.0001) (-4.675,0.0001) (-4.650,0.0003) (-4.625,0.0006) (-4.600,0.0013) (-4.575,0.0031) (-4.550,0.0074) (-4.525,0.0190) (-4.500,0.0707) (-4.475,0.0848) (-4.450,0.0560) (-4.425,0.0334) (-4.400,0.0191) (-4.375,0.0106) (-4.350,0.0058) (-4.325,0.0032) (-4.300,0.0017) (-4.275,0.0009) (-4.250,0.0005) (-4.225,0.0003) (-4.200,0.0001) (-4.175,0.0001) (-4.150,0.0000) (-4.125,0.0000) (-4.100,0.0000) (-4.075,0.0000) (-4.050,0.0000) (-4.025,0.0000) (-4.000,-0.0000) (-3.975,-0.0000) (-3.950,-0.0000) (-3.925,-0.0000) (-3.900,-0.0000) (-3.875,-0.0000) (-3.850,-0.0000) (-3.825,-0.0000) (-3.800,-0.0000) (-3.775,-0.0000) (-3.750,-0.0001) (-3.725,-0.0001) (-3.700,-0.0003) (-3.675,-0.0005) (-3.650,-0.0010) (-3.625,-0.0018) (-3.600,-0.0036) (-3.575,-0.0070) (-3.550,-0.0142) (-3.525,-0.0307) (-3.500,-0.0909) (-3.475,-0.1161) (-3.450,-0.0886) (-3.425,-0.0616) (-3.400,-0.0410) (-3.375,-0.0267) (-3.350,-0.0171) (-3.325,-0.0109) (-3.300,-0.0069) (-3.275,-0.0043) (-3.250,-0.0027) (-3.225,-0.0017) (-3.200,-0.0010) (-3.175,-0.0006) (-3.150,-0.0004) (-3.125,-0.0002) (-3.100,-0.0001) (-3.075,-0.0001) (-3.050,-0.0000) (-3.025,-0.0000) (-3.000,-0.0000) (-2.975,0.0000) (-2.950,0.0000) (-2.925,0.0000) (-2.900,0.0000) (-2.875,0.0001) (-2.850,0.0001) (-2.825,0.0002) (-2.800,0.0002) (-2.775,0.0004) (-2.750,0.0006) (-2.725,0.0009) (-2.700,0.0015) (-2.675,0.0024) (-2.650,0.0039) (-2.625,0.0064) (-2.600,0.0105) (-2.575,0.0176) (-2.550,0.0302) (-2.525,0.0547) (-2.500,0.1273) (-2.475,0.1691) (-2.450,0.1484) (-2.425,0.1197) (-2.400,0.0929) (-2.375,0.0706) (-2.350,0.0529) (-2.325,0.0392) (-2.300,0.0289) (-2.275,0.0212) (-2.250,0.0155) (-2.225,0.0112) (-2.200,0.0081) (-2.175,0.0058) (-2.150,0.0041) (-2.125,0.0028) (-2.100,0.0019) (-2.075,0.0012) (-2.050,0.0007) (-2.025,0.0003) (-2.000,-0.0000) (-1.975,-0.0003) (-1.950,-0.0005) (-1.925,-0.0008) (-1.900,-0.0011) (-1.875,-0.0014) (-1.850,-0.0019) (-1.825,-0.0025) (-1.800,-0.0033) (-1.775,-0.0044) (-1.750,-0.0059) (-1.725,-0.0079) (-1.700,-0.0108) (-1.675,-0.0147) (-1.650,-0.0201) (-1.625,-0.0279) (-1.600,-0.0388) (-1.575,-0.0549) (-1.550,-0.0791) (-1.525,-0.1188) (-1.500,-0.2122) (-1.475,-0.2819) (-1.450,-0.2808) (-1.425,-0.2613) (-1.400,-0.2353) (-1.375,-0.2079) (-1.350,-0.1815) (-1.325,-0.1571) (-1.300,-0.1350) (-1.275,-0.1154) (-1.250,-0.0980) (-1.225,-0.0828) (-1.200,-0.0693) (-1.175,-0.0575) (-1.150,-0.0469) (-1.125,-0.0375) (-1.100,-0.0290) (-1.075,-0.0211) (-1.050,-0.0138) (-1.025,-0.0068) (-1.000,0.0000) (-0.975,0.0068) (-0.950,0.0138) (-0.925,0.0212) (-0.900,0.0291) (-0.875,0.0377) (-0.850,0.0472) (-0.825,0.0579) (-0.800,0.0701) (-0.775,0.0841) (-0.750,0.1002) (-0.725,0.1189) (-0.700,0.1408) (-0.675,0.1665) (-0.650,0.1968) (-0.625,0.2328) (-0.600,0.2762) (-0.575,0.3293) (-0.550,0.3959) (-0.525,0.4846) (-0.500,0.6366) (-0.475,0.7790) (-0.450,0.8494) (-0.425,0.8945) (-0.400,0.9252) (-0.375,0.9465) (-0.350,0.9617) (-0.325,0.9725) (-0.300,0.9803) (-0.275,0.9859) (-0.250,0.9900) (-0.225,0.9929) (-0.200,0.9951) (-0.175,0.9966) (-0.150,0.9978) (-0.125,0.9986) (-0.100,0.9992) (-0.075,0.9996) (-0.050,0.9998) (-0.025,1.0000) (0.000,1.0000) (0.025,1.0000) (0.050,0.9998) (0.075,0.9996) (0.100,0.9992) (0.125,0.9986) (0.150,0.9978) (0.175,0.9966) (0.200,0.9951) (0.225,0.9929) (0.250,0.9900) (0.275,0.9859) (0.300,0.9803) (0.325,0.9725) (0.350,0.9617) (0.375,0.9465) (0.400,0.9252) (0.425,0.8945) (0.450,0.8494) (0.475,0.7790) (0.500,0.6366) (0.525,0.4846) (0.550,0.3959) (0.575,0.3293) (0.600,0.2762) (0.625,0.2328) (0.650,0.1968) (0.675,0.1665) (0.700,0.1408) (0.725,0.1189) (0.750,0.1002) (0.775,0.0841) (0.800,0.0701) (0.825,0.0579) (0.850,0.0472) (0.875,0.0377) (0.900,0.0291) (0.925,0.0212) (0.950,0.0138) (0.975,0.0068) (1.000,0.0000) (1.025,-0.0068) (1.050,-0.0138) (1.075,-0.0211) (1.100,-0.0290) (1.125,-0.0375) (1.150,-0.0469) (1.175,-0.0575) (1.200,-0.0693) (1.225,-0.0828) (1.250,-0.0980) (1.275,-0.1154) (1.300,-0.1350) (1.325,-0.1571) (1.350,-0.1815) (1.375,-0.2079) (1.400,-0.2353) (1.425,-0.2613) (1.450,-0.2808) (1.475,-0.2819) (1.500,-0.2122) (1.525,-0.1188) (1.550,-0.0791) (1.575,-0.0549) (1.600,-0.0388) (1.625,-0.0279) (1.650,-0.0201) (1.675,-0.0147) (1.700,-0.0108) (1.725,-0.0079) (1.750,-0.0059) (1.775,-0.0044) (1.800,-0.0033) (1.825,-0.0025) (1.850,-0.0019) (1.875,-0.0014) (1.900,-0.0011) (1.925,-0.0008) (1.950,-0.0005) (1.975,-0.0003) (2.000,-0.0000) (2.025,0.0003) (2.050,0.0007) (2.075,0.0012) (2.100,0.0019) (2.125,0.0028) (2.150,0.0041) (2.175,0.0058) (2.200,0.0081) (2.225,0.0112) (2.250,0.0155) (2.275,0.0212) (2.300,0.0289) (2.325,0.0392) (2.350,0.0529) (2.375,0.0706) (2.400,0.0929) (2.425,0.1197) (2.450,0.1484) (2.475,0.1691) (2.500,0.1273) (2.525,0.0547) (2.550,0.0302) (2.575,0.0176) (2.600,0.0105) (2.625,0.0064) (2.650,0.0039) (2.675,0.0024) (2.700,0.0015) (2.725,0.0009) (2.750,0.0006) (2.775,0.0004) (2.800,0.0002) (2.825,0.0002) (2.850,0.0001) (2.875,0.0001) (2.900,0.0000) (2.925,0.0000) (2.950,0.0000) (2.975,0.0000) (3.000,-0.0000) (3.025,-0.0000) (3.050,-0.0000) (3.075,-0.0001) (3.100,-0.0001) (3.125,-0.0002) (3.150,-0.0004) (3.175,-0.0006) (3.200,-0.0010) (3.225,-0.0017) (3.250,-0.0027) (3.275,-0.0043) (3.300,-0.0069) (3.325,-0.0109) (3.350,-0.0171) (3.375,-0.0267) (3.400,-0.0410) (3.425,-0.0616) (3.450,-0.0886) (3.475,-0.1161) (3.500,-0.0909) (3.525,-0.0307) (3.550,-0.0142) (3.575,-0.0070) (3.600,-0.0036) (3.625,-0.0018) (3.650,-0.0010) (3.675,-0.0005) (3.700,-0.0003) (3.725,-0.0001) (3.750,-0.0001) (3.775,-0.0000) (3.800,-0.0000) (3.825,-0.0000) (3.850,-0.0000) (3.875,-0.0000) (3.900,-0.0000) (3.925,-0.0000) (3.950,-0.0000) (3.975,-0.0000) (4.000,-0.0000) (4.025,0.0000) (4.050,0.0000) (4.075,0.0000) (4.100,0.0000) (4.125,0.0000) (4.150,0.0000) (4.175,0.0001) (4.200,0.0001) (4.225,0.0003) (4.250,0.0005) (4.275,0.0009) (4.300,0.0017) (4.325,0.0032) (4.350,0.0058) (4.375,0.0106) (4.400,0.0191) (4.425,0.0334) (4.450,0.0560) (4.475,0.0848) (4.500,0.0707) (4.525,0.0190) (4.550,0.0074) (4.575,0.0031) (4.600,0.0013) (4.625,0.0006) (4.650,0.0003) (4.675,0.0001) (4.700,0.0001) (4.725,0.0000) (4.750,0.0000) (4.775,0.0000) (4.800,0.0000) (4.825,0.0000) (4.850,0.0000) (4.875,0.0000) (4.900,0.0000) (4.925,0.0000) (4.950,0.0000) (4.975,0.0000) (5.000,-0.0000)};
\addlegendentry{$\varphi_\perp(t)$}
\addplot[black,dashed,domain=-4:4,samples=121] {2^(0.25)*exp(-pi*x^2)};
\addlegendentry{Gaussian $\varphi(t)$}
\end{axis}
\end{tikzpicture}\\[2pt]
{\small (b) The pulse in the time domain}
\end{minipage}
\caption{The Zak-normalized Gaussian $\varphi_\perp$, which attains the sharp price of lattice structure. (a) The Zak transform has modulus one, and each arrow shows its phase. The phase is constant on three sides of the cell and turns once on the fourth side, which forces a vortex (red dot). (b) The vortex creates slowly decaying tails: the energy of the pulse outside $[-R,R]$ decays only like $R^{-2}$. These tails cost the factor $\frac12\log\frac1s$. The pulse is equal to its own Fourier transform.}\label{fig:vortex}
\end{figure}

The mechanism behind the lattice price is easy to describe. The Zak transform maps a pulse to a function $F$ of two variables on a unit cell. The shifted copies of the pulse form an orthonormal basis if and only if $\abs{F}=1$ everywhere, so $F$ only has a phase. The lattice structure fixes how $F$ continues from one cell to the next, and it forces the phase to turn once when we walk around the cell. A phase that turns once around a closed curve cannot be continuous inside it. There must be a point around which the phase turns, like the water around a drain. We call this point a \emph{vortex}; see \cref{fig:vortex}(a).

At distance $r$ from the vortex, the phase has a gradient of size $1/r$. The channel moves $F$ by random steps of size about $\sqrt{s}$, so the lost energy is proportional to the integral of the squared gradient, except that distances below $\sqrt s$ do not count. This integral is
\[
\int_{\sqrt s}^{1}\frac{1}{r^2}\;2\pi r\,\dd r=2\pi\log\frac1{\sqrt s}=\pi\log\frac1s .
\]
The channel contributes the factor $s/(2\pi)$, and the product is $\frac12s\log\frac1s$. \Cref{thm:price} says that no pulse and no lattice can beat this simple calculation by more than a constant times $s$.

\subsection{Related work}\label{subsec:related}

\emph{Single pulses.} The smallest deficit of a single pulse for a Gaussian law was found by Caves and W\'odkiewicz \cite{CavesWodkiewicz2004} in quantum optics, where the deficit is one minus the fidelity of a channel with random displacements. Jung \cite{Jung2006} gave a second proof, which is based on Lieb's inequality for ambiguity functions \cite{Lieb1990} and also covers other weights. We use this result as a benchmark and recall its short proof. What we add is \cref{prop:general-single}, which extends the benchmark to general scattering functions.

\emph{Pulse design.} Kozek and Molisch \cite{KozekMolisch1998}, Strohmer and Beaver \cite{StrohmerBeaver2003}, Jung and Wunder \cite{JungWunder2007}, and Matz et al.\ \cite{Matz2007} designed pulses and lattices for doubly dispersive channels, mostly below the critical density of one symbol per unit area of the time-frequency plane. In a related line of work, Durisi et al.\ \cite{Durisi2010} studied the noncoherent capacity of underspread channels with such pulses. Our results give the limit that every lattice design at critical density must obey, and they quantify what the geometry of the lattice can contribute.

\emph{Balian-Low theorems.} The classical theorem says that a pulse that generates an orthonormal basis by time-frequency shifts on a lattice has infinite time or frequency variance. For our problem, this only implies that the ratio of the deficit to $s$ is unbounded as $s\to0$. Nitzan and Olsen \cite{NitzanOlsen2013} proved a quantitative version, which implies the order $s\log\frac1s$ but not the constant. Caragea et al.\ \cite{Caragea2021} proved quantitative versions for lattice systems that do not span the whole space, with an explicit constant in the orthonormal case; \cref{thm:leakage} is related to their work. An orthonormal Gabor basis that is defined by the phase of a Zak transform was constructed by Jensen, H\o holdt, and Justesen \cite{Jensen1988}, and Benedetto, Czaja, and Powell \cite{BenedettoCzajaPowell2006} showed that it is nearly optimal for a nonsymmetric version of the theorem. In the finite-dimensional setting, Lammers and Stampe \cite{LammersStampe2015} formulated a finite Balian-Low conjecture, which Nitzan and Olsen \cite{NitzanOlsen2019} proved. Very recently, Park \cite{Park2026} determined the leading constant for one pulse in $\C^{d^2}$, with an error term of the order $\log\log d$. \Cref{thm:price} concerns continuous time, all lattices, any number of pulses per period, and the average over a random channel, and its error term is bounded.

\emph{Vortices.} The lower bound in \cref{thm:price} uses ideas from the analysis of the Ginzburg-Landau model of superconductivity \cite{BethuelBrezisHelein1994,Sandier1998,Jerrard1999,SandierSerfaty2007}, where the energy of a vortex also grows logarithmically. The same topological obstruction appears in solid-state physics. The Wannier functions of a Chern insulator cannot have finite variance \cite{Monaco2018}, and the best ones have a vortex in the Brillouin zone \cite{Gunawardana2024}.

\emph{Orthonormal bases without structure.} Bourgain \cite{Bourgain1988} constructed an orthonormal basis whose elements are uniformly localized in time and frequency, almost as well as a Gaussian. Jaming and Powell \cite{JamingPowell2007}, Malinnikova \cite{Malinnikova2010}, and Gr\"ochenig and Malinnikova \cite{GrochenigMalinnikova2013} described the limits of such constructions. We show what they mean for interference.

\emph{Random signals for sensing.} In integrated sensing and communication, the data-dependent sidelobes of the ambiguity function mask weak targets. Recent results identify OFDM as the best modulation for ranging with QAM and PSK data \cite{Liu2024OFDM}, and they show that no modulation is optimal over a two-dimensional delay-Doppler region \cite{ZhangLiu2025}. The same deficit as above controls these sidelobes; see \cref{subsec:sensing}.

\subsection{Organization and notation}

\Cref{sec:problem} defines the problem. \Cref{sec:tools} collects the tools. \Cref{sec:orth} treats a single pulse and orthonormal bases, and \cref{sec:lattice} states and discusses the results on lattice structure. The lower bound in \cref{thm:price} is the main technical result, and \cref{sec:proof} is devoted to its proof. \Cref{sec:excess} is about excess bandwidth, \cref{sec:numerics} contains numerical results, and \cref{sec:conclusion} concludes the paper. The remaining proofs are given in the appendices.

We write $\ip fg=\int f\,\overline g$, which is linear in the first argument, and $\norm\cdot$ is the norm of $\Ltwo$. The Fourier transform is $\hat f(\xi)=\int f(t)\e^{-2\pi\ii t\xi}\,\dd t$. Vectors in $\R^2$ are columns, $\abs\cdot$ is the Euclidean norm, and $\norm\cdot_{\mathrm{op}}$ and $\norm\cdot_{\mathrm F}$ are the operator norm and the Frobenius norm of a matrix. For a symmetric $2\times2$ matrix, $\adj(M)=(\det M)M^{-1}$ denotes the adjugate, which is also defined when $M$ is singular. We write $M\succ0$ if $M$ is positive definite. We use $J=\begin{psmallmatrix}0&1\\-1&0\end{psmallmatrix}$, and we note that $J\tp MJ=\adj(M)$ for symmetric $M$. A lattice is a set $\Lambda=B\Z^2$ with an invertible matrix $B\in\R^{2\times2}$, and its covolume is $\abs{\det B}$, the area of one period. All logarithms are natural.

\section{Problem formulation}\label{sec:problem}

\subsection{Time-frequency shifts}

A delay $\tau$ and a frequency shift $\nu$ act on a signal $f\in\Ltwo$ by the operator
\begin{equation}\label{eq:shift}
\pi(z)f(t)=\e^{-\pi\ii\tau\nu}\,\e^{2\pi\ii\nu t}f(t-\tau),\qquad z=(\tau,\nu)\tp\in\R^2 .
\end{equation}
The constant phase factor $\e^{-\pi\ii\tau\nu}$ has no influence on our results, since they only involve absolute values. We include it because it makes the composition rule symmetric:
\begin{equation}\label{eq:CCR}
\pi(z)\pi(z')=\e^{\pi\ii\sy z{z'}}\,\pi(z+z'),\qquad \sy z{z'}:=\nu\tau'-\tau\nu',\qquad \pi(z)^*=\pi(-z).
\end{equation}
In particular, $\pi(z)$ and $\pi(z')$ commute up to a phase factor, namely $\pi(-z')\pi(z)\pi(z')=\e^{2\pi\ii\sy z{z'}}\pi(z)$. The \emph{ambiguity function} of $g$ is
\[
A_g(z):=\ip g{\pi(z)g},\qquad z\in\R^2 .
\]
For a unit-norm pulse, $\abs{A_g(z)}^2$ is the fraction of the energy that remains in the pulse after the shift by $z$. The following observation shows that this fraction is always smaller than one.

\begin{proposition}\label{prop:no-eigen}
For $z\ne0$, the operator $\pi(z)$ has no eigenvector in $\Ltwo$. Hence, $\abs{A_g(z)}<1$ for every unit-norm $g$ and every $z\neq0$.
\end{proposition}

\begin{proof}
Suppose that $\pi(z)g=\lambda g$ and $\norm g=1$. Then $\abs\lambda=1$. By \eqref{eq:CCR}, $\pi(z)^k=\pi(kz)$, so $\abs{A_g(kz)}=1$ for all $k\in\N$. This contradicts $A_g(kz)\to0$ as $k\to\infty$ (\cref{lem:basic}(b)). If $\abs{\ip g{\pi(z)g}}=1$, then equality holds in the Cauchy-Schwarz inequality, and $g$ is an eigenvector.
\end{proof}

\subsection{Channel, receiver, and interference}\label{subsec:channel}

We consider a channel with uncorrelated scattering. The channel operator is $\mathbf H=\sum_{p=1}^Ph_p\,\pi(z_p)$, where the path gains $h_p$ are zero-mean and pairwise uncorrelated with $\sum_p\E\abs{h_p}^2=1$. The delay-Doppler shifts $z_p$ are independent of the gains, and each of them has the distribution $w$ on $\R^2$. We call $w$ the \emph{spread law} of the channel. The wide-sense stationary uncorrelated-scattering (WSSUS) model of Bello \cite{Bello1963} has the same second-order statistics, and $w$ is then the normalized scattering function.

The transmitter sends $x=\sum_{k\in\mathcal K}s_kg_k$. The pulses $\{g_k\}_{k\in\mathcal K}$ are orthonormal, and the data symbols $s_k$ are independent, zero-mean, and of unit power. The receiver correlates the received signal with each pulse and obtains
\[
r_k=\ip{\mathbf Hx}{g_k}=s_k\ip{\mathbf Hg_k}{g_k}+\sum_{l\in\mathcal K\setminus\{k\}}s_l\ip{\mathbf Hg_l}{g_k}.
\]
The first term is useful, and the second one is interference. The noise is omitted, since we are interested in the limit that the interference imposes.

\begin{definition}[Deficit]\label{def:deficit}
Let $w$ be a probability measure on $\R^2$. The \emph{deficit} of a unit-norm pulse $g$ is
\[
\dft_w(g):=1-\int_{\R^2}\abs{A_g(z)}^2\,\dd w(z).
\]
\end{definition}

\begin{proposition}\label{prop:comm}
In the model above, the useful power of symbol $k$ is $1-\dft_w(g_k)$, and the interference power satisfies
\[
I_k(\mathcal K):=\sum_{l\in\mathcal K\setminus\{k\}}\int\abs{\ip{g_k}{\pi(z)g_l}}^2\,\dd w(z)\ \le\ \dft_w(g_k).
\]
If $\{g_k\}_{k\in\N}$ is an orthonormal basis of $\Ltwo$ and the finite sets $\mathcal K\ni k$ increase to $\N$, then $I_k(\mathcal K)$ increases to $\dft_w(g_k)$.
\end{proposition}

\begin{proof}
The gains are uncorrelated, zero-mean, and independent of the shifts. Therefore, $\E\abs{\ip{\mathbf Hf}{g}}^2=\int\abs{\ip{\pi(z)f}{g}}^2\,\dd w(z)$ for all $f,g\in\Ltwo$. This gives the useful power. Since the symbols are uncorrelated, the interference power is the sum of the powers of the individual terms, which is the sum in the proposition. Bessel's inequality for the unit vector $\pi(z)^*g_k$ gives $\sum_{l\ne k}\abs{\ip{g_k}{\pi(z)g_l}}^2\le1-\abs{A_{g_k}(z)}^2$. Equality holds for an orthonormal basis by Parseval's identity, and the limit follows from monotone convergence.
\end{proof}

Hence, in a fully loaded orthonormal basis, the SIR of symbol $k$ is
\begin{equation}\label{eq:SIR}
\mathrm{SIR}_k=\frac{1-\dft_w(g_k)}{\dft_w(g_k)} .
\end{equation}
Minimizing the interference is the same as minimizing the deficit. This is the quantity that we study in the rest of the paper. For a finite set of pulses, the interference is smaller, but symbols in the interior of a large block come close to \eqref{eq:SIR}.

A remark on the scope is in order. We consider a receiver with one coefficient per symbol, which is the simplest and most common receiver for multicarrier systems. A receiver that processes many symbols jointly, as it is done for OTFS modulation \cite{Hadani2017}, can remove a part of the interference at the price of a higher complexity. In that case, the deficit measures how much interference there is to remove.

\subsection{The normalized spread}

Let $\Sigma_w:=\int zz\tp\,\dd w(z)$ be the matrix of second moments of the spread law. We always assume that it is finite and positive definite. The \emph{normalized spread} is
\begin{equation}\label{eq:spread}
s_w:=2\pi\sqrt{\det\Sigma_w}.
\end{equation}
If the delay and the Doppler shift are uncorrelated, then $s_w=2\pi\sigma_\tau\sigma_\nu$, where $\sigma_\tau$ and $\sigma_\nu$ are their root-mean-square values. We do not subtract the mean, because a delay or Doppler offset that the receiver does not compensate for also moves energy out of the pulse. The normalized spread does not change when time is rescaled, and it does not depend on units.

To let the spread go to zero, we scale the law. For $\epsilon>0$, let $w_\epsilon$ be the distribution of $\epsilon z$ when $z$ has the distribution $w$. Then $s_{w_\epsilon}=\epsilon^2s_w$. A law $w$ is called \emph{regular} if it has a density and finite fourth moments. This includes the standard scattering functions, for example Gaussian laws, uniform laws on bounded sets, and an exponential power-delay profile combined with Jakes' Doppler spectrum.

\subsection{Three classes of pulses}

We compare the smallest worst-case deficits over three nested classes:
\begin{align}
\Phi_1(w)&:=\inf_{\norm g=1}\dft_w(g), &&\text{(one pulse, no constraint)}\notag\\
\Phi_\ON(w)&:=\inf_{\{g_k\}\text{ ONB}}\ \sup_{k}\dft_w(g_k), &&\text{(orthonormal bases of $\Ltwo$)}\label{eq:floors}\\
\Phi_\lat^{(N)}(w)&:=\inf_{(g_1,\dots,g_N;\Lambda)}\ \max_{n\le N}\dft_w(g_n). &&\text{(lattice structure, $N$ pulses per period)}\notag
\end{align}
The last infimum is over all lattices $\Lambda$ and all pulses $g_1,\dots,g_N$ for which $\{\pi(\lambda)g_n:\lambda\in\Lambda,\ n\le N\}$ is an orthonormal basis of $\Ltwo$. We call such a basis \emph{periodic} with $N$ pulses per period. For $N=1$, it is an orthonormal Gabor basis, which is the structure of single-pulse multicarrier systems at the critical density. All elements $\pi(\lambda)g_n$ with the same $n$ have the same deficit (\cref{lem:basic}(c)). Therefore,
\begin{equation}\label{eq:chain}
\Phi_1(w)\le\Phi_\ON(w)\le\Phi_\lat^{(N)}(w)\le\Phi_\lat^{(1)}(w),
\end{equation}
where the last inequality holds because a Gabor basis for $\Lambda$ is periodic with $N$ pulses per period for every sublattice of index $N$.

\subsection{The same quantity in sensing and in optics}\label{subsec:sensing}

The deficit also appears in two other problems. We mention them briefly, because they show that our results are not tied to one receiver architecture.

\emph{Sensing with random data.} Suppose that a radar uses the data signal $x=\sum_{k=1}^Ns_kg_k$ as its waveform. The matched-filter output for a target with delay-Doppler shift $z$ is the ambiguity function $A_x(z)$, which is random because of the data.

\begin{proposition}\label{prop:sensing}
Let $\{g_k\}_{k=1}^N$ be orthonormal, let $P$ be the projection onto their span, and let the symbols be independent and identically distributed with $\E s_k=\E s_k^2=0$, $\E\abs{s_k}^2=1$, and $\E\abs{s_k}^4=\kappa$. Then,
\[
\E\abs{A_x(z)}^2=\abs{\Tr(P\pi(z))}^2+\norm{P\pi(z)P}_\HS^2+(\kappa-2)\sum_{k=1}^N\abs{A_{g_k}(z)}^2 .
\]
Let $\mathsf I:=\sum_kI_k(\{1,\dots,N\})$ be the total interference and $\mathsf U:=\sum_k(1-\dft_w(g_k))$ the total useful power in the communication problem. The $w$-average of the random part $\E\abs{A_x}^2-\abs{\Tr(P\pi)}^2$ is equal to $\mathsf I+(\kappa-1)\mathsf U$, and $\mathsf I+\mathsf U$ depends only on the span of the pulses.
\end{proposition}

The proof is given in \cref{app:prelim}. For PSK data ($\kappa=1$), the random sidelobes are exactly the interference. For all constellations with $\kappa<2$, and a given signal space, the pulses that minimize the interference also minimize the random sidelobes. Communication and sensing want the same pulses.

\emph{Temporal modes of light.} A photon in the temporal mode $g_l$ that experiences random timing jitter and a random Doppler shift is detected in the mode $g_k$ with probability $\int\abs{\ip{g_k}{\pi(z)g_l}}^2\,\dd w(z)$ \cite{Brecht2015}. The deficit is then the crosstalk of a complete set of modes.

\section{Tools from time-frequency analysis}\label{sec:tools}

This section collects the facts that we need. Proofs of the statements that are not standard are given in \cref{app:prelim}.

\subsection{Ambiguity functions and linear changes of the time-frequency plane}

For $f,g\in\Ltwo$, let $A_{f,g}(z):=\ip f{\pi(z)g}$ be the cross-ambiguity function, so that $A_g=A_{g,g}$.

\begin{lemma}[Basic properties {\cite[Ch.~3]{Grochenig2001}}]\label{lem:basic}
Let $f,g\in\Ltwo$.
\begin{enumerate}[(a)]
\item (Moyal) $\int_{\R^2}\abs{A_{f,g}(z)}^2\,\dd z=\norm f^2\norm g^2$.
\item $A_{f,g}$ is continuous, $\abs{A_{f,g}}\le\norm f\norm g$, and $A_{f,g}(z)\to0$ as $\abs z\to\infty$.
\item For $u\in\R^2$, $A_{\pi(u)g}(z)=\e^{-2\pi\ii\sy zu}A_g(z)$. In particular, $\dft_w(\pi(u)g)=\dft_w(g)$.
\end{enumerate}
\end{lemma}

The \emph{metaplectic operators} translate linear maps of the time-frequency plane into unitary operators on signals. Let $\SL$ be the group of real $2\times2$ matrices with determinant one.

\begin{lemma}[Metaplectic covariance {\cite[Ch.~4]{Folland1989}, \cite[Ch.~9]{Grochenig2001}}]\label{lem:metaplectic}
For every $S\in\SL$, there is a unitary operator $\mu(S)$ on $\Ltwo$ such that $\mu(S)\pi(z)\mu(S)^{-1}=\pi(Sz)$ for all $z\in\R^2$. Hence, $A_{\mu(S)f,\mu(S)g}(z)=A_{f,g}(S^{-1}z)$.
\end{lemma}

For example, a dilation of the time axis corresponds to $S=\diag(a,1/a)$, the Fourier transform to $S=J$, and multiplication by the chirp $\e^{\ii\pi kt^2}$ to a shear. If $S_\#w$ denotes the distribution of $Sz$ when $z$ has the distribution $w$, then \cref{lem:metaplectic} gives
\begin{equation}\label{eq:covariance}
\dft_{S_\#w}(\mu(S)g)=\dft_w(g),\qquad \Sigma_{S_\#w}=S\Sigma_wS\tp,\qquad s_{S_\#w}=s_w .
\end{equation}
Therefore, we can change coordinates such that $\Sigma_w$ becomes a multiple of the identity. For this purpose, we write $\Sigma_w=\sigma^2SS\tp$ with
\begin{equation}\label{eq:sigma}
\sigma^2:=\sqrt{\det\Sigma_w}=\frac{s_w}{2\pi},\qquad S\in\SL .
\end{equation}

\subsection{Spread of a pulse}

The Gaussian pulse $\vphi(t):=2^{1/4}\e^{-\pi t^2}$ has unit norm, and
\begin{equation}\label{eq:AF-gauss}
A_\vphi(z)=\e^{-\pi\abs z^2/2}.
\end{equation}
Let $Xg(t)=tg(t)$, and let $D=\frac1{2\pi\ii}\frac{\dd}{\dd t}$ be the frequency operator, that is, $\widehat{Dg}(\xi)=\xi\hat g(\xi)$. We write $\cD$ for the set of unit-norm pulses with finite spread, i.e., $\int t^2\abs{g(t)}^2\dd t<\infty$ and $\int\xi^2\abs{\hat g(\xi)}^2\dd\xi<\infty$. For $g\in\cD$ with mean time $\bar t=\ip{Xg}g$ and mean frequency $\bar f=\ip{Dg}g$, the covariance matrix of the pulse is
\[
C_g:=\begin{pmatrix}\sigma_t^2&c\\c&\sigma_f^2\end{pmatrix},\qquad
\begin{aligned}
\sigma_t^2&=\norm{(X-\bar t)g}^2,\quad\sigma_f^2=\norm{(D-\bar f)g}^2,\\
c&=\Real\ip{(X-\bar t)g}{(D-\bar f)g}.
\end{aligned}
\]

\begin{lemma}[Uncertainty principle]\label{lem:covariance}
Let $g\in\cD$.
\begin{enumerate}[(a)]
\item $C_{\pi(u)g}=C_g$ for $u\in\R^2$, and $C_{\mu(S)g}=SC_gS\tp$ for $S\in\SL$.
\item (Robertson-Schr\"odinger) $\det C_g\ge\frac1{16\pi^2}$, with equality if and only if $g=c\,\pi(u)\mu(S)\vphi$ for some $\abs c=1$, $u\in\R^2$, and $S\in\SL$.
\end{enumerate}
\end{lemma}

\subsection{A dual formula for the deficit}

The deficit can be written as an average over a probability density that only depends on the pulse. For a unit-norm $g$ and a spread law $w$, define
\begin{equation}\label{eq:psi}
p_g(\xi):=\abs{A_g(J\xi)}^2,\qquad \psi_w(\xi):=\int_{\R^2}\big(1-\cos(2\pi z\cdot\xi)\big)\,\dd w(z),\qquad\xi\in\R^2 .
\end{equation}
By Moyal's identity, $p_g$ is a probability density. It is the squared ambiguity function, rotated by $90^\circ$.

\begin{lemma}[Dual formula]\label{lem:dual}
For every spread law $w$ and every unit-norm $g$,
\[
\dft_w(g)=\int_{\R^2}\psi_w(\xi)\,p_g(\xi)\,\dd\xi .
\]
Moreover, $\int\xi\xi\tp p_g(\xi)\,\dd\xi=2\adj(C_g)$ if $g\in\cD$, and $\int\abs\xi^2p_g(\xi)\,\dd\xi=\infty$ if $g\notin\cD$.
\end{lemma}

The rotation has a simple meaning. A pulse with a large bandwidth is sensitive to delays, and a long pulse is sensitive to Doppler shifts. The function $\psi_w$ is the price for energy at $\xi$: it vanishes at the origin and grows quadratically for small $\xi$. To minimize the deficit means to concentrate the ambiguity function near the origin.

\subsection{From Gaussian laws to general laws}

Gaussian laws are the easiest ones to analyze. The next lemma shows that this is no real restriction for lower bounds. For a Gaussian law with mean zero and covariance matrix $\Sigma$, we have $\psi_w(\xi)=1-\e^{-2\pi^2\xi\tp\Sigma\xi}$.

\begin{lemma}[Gaussian domination]\label{lem:domination}
Let $w$ be a regular spread law. There is a constant $\kappa_w\ge1$ such that, for all $\epsilon>0$ and all unit-norm $g$,
\[
\dft_{w_\epsilon}(g)\ \ge\ \frac1{\kappa_w}\,\dft_{G_\epsilon}(g),
\]
where $G_\epsilon$ is the Gaussian law with mean zero and covariance matrix $\kappa_w\Sigma_{w_\epsilon}$. Its normalized spread is $\kappa_ws_{w_\epsilon}$.
\end{lemma}

\begin{proof}
By \cref{lem:dual} and $\psi_{w_\epsilon}(\xi)=\psi_w(\epsilon\xi)$, it is sufficient to find $\kappa\ge1$ such that
\begin{equation}\label{eq:domination}
\psi_w(\xi)\ge\frac1\kappa\big(1-\e^{-\kappa Y}\big)\quad\text{for all }\xi\in\R^2,\qquad Y:=2\pi^2\,\xi\tp\Sigma_w\xi .
\end{equation}
\emph{Small $\xi$.} Let $\lambda$ be the smallest eigenvalue of $\Sigma_w$, and let $K:=\frac1{6\lambda^2}\int\abs z^4\,\dd w$. We have $\int(z\cdot\xi)^4\,\dd w\le\abs\xi^4\int\abs z^4\,\dd w$ and $\abs\xi^2\le Y/(2\pi^2\lambda)$. Therefore, the inequality $1-\cos x\ge\frac{x^2}2-\frac{x^4}{24}$ gives $\psi_w(\xi)\ge Y-KY^2$. On the other hand, $1-\e^{-y}\le\frac{2y}{y+2}$ for $y\ge0$. For $Y\le\frac1{2K}$, the inequality \eqref{eq:domination} therefore follows from $(1-KY)(\kappa Y+2)\ge2$, that is, from $\kappa(1-KY)\ge2K$, which is true for $\kappa\ge4K$.

\emph{Large $\xi$.} The function $\psi_w$ is continuous. It is positive for $\xi\ne0$, since a law with a density cannot be concentrated on the parallel lines $\{z:z\cdot\xi\in\Z\}$. It tends to $1$ as $\abs\xi\to\infty$ by the Riemann-Lebesgue lemma. Therefore, $c_*:=\inf\{\psi_w(\xi):Y\ge\frac1{2K}\}$ is positive, and \eqref{eq:domination} holds for $Y\ge\frac1{2K}$ if $\kappa\ge1/c_*$. We can take $\kappa_w=\max\{1,4K,1/c_*\}$.
\end{proof}

The constant $\kappa_w$ depends on the shape of the scattering function but not on its size. It is moderate in typical cases. A numerical evaluation of \eqref{eq:domination} gives $\kappa_w=1.07$ for the uniform law on a disc, $\kappa_w=1.15$ for independent and uniformly distributed delay and Doppler, and $\kappa_w=3.00$ for an exponential power-delay profile with compensated mean delay and Jakes' Doppler spectrum. The lemma turns every lower bound for Gaussian laws into a lower bound for all regular laws, with the correct leading term. We use this fact several times.

\section{Uncertainty has a price, orthogonality does not}\label{sec:orth}

\subsection{Benchmark: a single pulse}

We start with a single pulse and no constraint. For Gaussian laws, the answer is known. We include the short proof of Jung \cite{Jung2006}, since the result is the benchmark for the rest of the paper. It holds even if the receiver uses a pulse $\gamma$ that differs from the transmitted pulse $g$. It also follows from the majorization theorem for bosonic Gaussian channels \cite{MariGiovannettiHolevo2014}.

\begin{proposition}[Single pulse, Gaussian law \cite{CavesWodkiewicz2004,Jung2006}]\label{prop:benchmark}
Let $w$ be the Gaussian law with mean zero and covariance matrix $\Sigma\succ0$, and let $s=2\pi\sqrt{\det\Sigma}$. For all unit-norm $g,\gamma\in\Ltwo$,
\[
\int_{\R^2}\abs{\ip\gamma{\pi(z)g}}^2\,\dd w(z)\le\frac1{1+s} .
\]
Equality holds for the matched Gaussian pulse $g=\gamma=\mu(S)\vphi$ with $S$ from \eqref{eq:sigma}. Hence, $\Phi_1(w)=\dfrac s{1+s}$.
\end{proposition}

\begin{proof}
Lieb's inequality \cite{Lieb1990} states that $\int\abs{A_{\gamma,g}}^{2q}\,\dd z\le\frac1q$ for $q\ge1$. We combine it with H\"older's inequality for the exponents $q=1/\theta$ and $q'=1/(1-\theta)$ with $\theta\in(0,1)$. The density of $w$ satisfies $\int w^r=s^{1-r}/r$ for $r\ge1$. This gives
\[
\int\abs{A_{\gamma,g}}^2w\,\dd z\le q^{-1/q}\Big(\int w^{q'}\Big)^{1/q'}=\theta^\theta(1-\theta)^{1-\theta}s^{-\theta}.
\]
The right side is smallest at $\theta=s/(1+s)$, where it is equal to $1/(1+s)$. For the matched Gaussian, we can assume $S=I$ by \eqref{eq:covariance}. Then \eqref{eq:AF-gauss} and $\Sigma=\sigma^2I$ give $\int\abs{A_\vphi}^2\dd w=(1+2\pi\sigma^2)^{-1}=1/(1+s)$.
\end{proof}

With \cref{lem:domination}, the benchmark extends to general scattering functions.

\begin{proposition}[Single pulse, general law]\label{prop:general-single}
For every spread law, $\Phi_1(w)\le s_w$. If $w$ is regular, then for all $\epsilon>0$,
\[
\frac{s_{w_\epsilon}}{1+\kappa_ws_{w_\epsilon}}\ \le\ \Phi_1(w_\epsilon)\ \le\ s_{w_\epsilon} .
\]
\end{proposition}

\begin{proof}
The lower bound follows from \cref{lem:domination} and \cref{prop:benchmark}, because the Gaussian law $G_\epsilon$ has normalized spread $\kappa_ws_{w_\epsilon}$. The upper bound is \cref{thm:second-order}(a) below, applied to the matched Gaussian pulse.
\end{proof}

A single pulse therefore loses the fraction $s_w$ of its energy, up to a relative error of the order $s_w$. The details of the scattering function do not matter to first order.

\subsection{The second-moment bound}

The next result describes the deficit of a given pulse. Part (a) is the one that we use for orthonormal bases. It holds for every spread, not only in a limit, and it depends on the pulse only through the covariance matrix.

\begin{proposition}[Second-moment law]\label{thm:second-order}
Let $w$ be a spread law.
\begin{enumerate}[(a)]
\item If $g\in\cD$, then $\dft_w(g)\le4\pi^2\Tr\big(\adj(C_g)\Sigma_w\big)$.
\item If $g\in\cD$, then $\lim_{\epsilon\to0}\epsilon^{-2}\dft_{w_\epsilon}(g)=4\pi^2\Tr\big(\adj(C_g)\Sigma_w\big)$.
\item If $g\notin\cD$ has unit norm, then $\lim_{\epsilon\to0}\epsilon^{-2}\dft_{w_\epsilon}(g)=\infty$.
\item If $g\in\cD$, then $4\pi^2\Tr\big(\adj(C_g)\Sigma_w\big)\ge s_w$. Equality holds if and only if $C_g=\frac1{4\pi\sigma^2}\Sigma_w$ with $\sigma^2=\sqrt{\det\Sigma_w}$. The pulses with this covariance matrix are the shifted copies of the matched Gaussian $\mu(S)\vphi$.
\end{enumerate}
\end{proposition}

\begin{proof}
(a) The inequality $1-\cos x\le x^2/2$ gives $\psi_w(\xi)\le2\pi^2\xi\tp\Sigma_w\xi$. By \cref{lem:dual},
\[
\dft_w(g)\le2\pi^2\int\xi\tp\Sigma_w\xi\,p_g(\xi)\,\dd\xi=2\pi^2\Tr\Big(\Sigma_w\int\xi\xi\tp p_g(\xi)\,\dd\xi\Big)=4\pi^2\Tr\big(\Sigma_w\adj(C_g)\big).
\]
(b) We have $\epsilon^{-2}\psi_{w}(\epsilon\xi)\to2\pi^2\xi\tp\Sigma_w\xi$ for every $\xi$, and the left side is bounded by the right side. Dominated convergence gives the claim. (c) By Fatou's lemma, the limit inferior is at least $2\pi^2\int\xi\tp\Sigma_w\xi\,p_g(\xi)\,\dd\xi$, which is infinite by \cref{lem:dual}, since $\Sigma_w\succ0$. (d) For positive definite $2\times2$ matrices, $\Tr(M_1M_2)\ge2\sqrt{\det M_1\det M_2}$, with equality if and only if $M_2$ is a multiple of $M_1^{-1}$. Together with \cref{lem:covariance}(b), this gives
\[
4\pi^2\Tr\big(\adj(C_g)\Sigma_w\big)\ge8\pi^2\sqrt{\det C_g}\sqrt{\det\Sigma_w}\ge8\pi^2\cdot\frac1{4\pi}\cdot\sqrt{\det\Sigma_w}=s_w .
\]
Equality requires $\det C_g=1/(16\pi^2)$ and that $\Sigma_w$ is a multiple of $\adj(C_g)^{-1}$, i.e., of $C_g$.
\end{proof}

As an example, consider the Hermite function $\vphi_m$ of order $m$, whose covariance matrix is $\frac{2m+1}{4\pi}I$. For an isotropic law, its deficit is at most $(2m+1)s_w$, and this is the exact value to first order. For the temporal modes of light from \cref{subsec:sensing}, this means that only the modes with $(2m+1)s_w\ll1$ are useful.

\subsection{Orthogonality is free}

We now ask whether all elements of an orthonormal basis can be as good as the best single pulse. The Balian-Low theorem suggests a negative answer, but it only applies to bases with lattice structure. Without that structure, the answer is positive. The key input is a theorem of Bourgain. Recall that the Gaussian $\vphi$ has $\sigma_t^2=\sigma_f^2=1/(4\pi)$, which is the smallest value that both variances can have at the same time.

\begin{proposition}[Bourgain \cite{Bourgain1988}]\label{thm:bourgain-basis}
For every $\delta>0$, there is an orthonormal basis $\{b_k\}_{k\in\N}$ of $\Ltwo$ such that $\sigma_t^2(b_k)\le\frac{1+\delta}{4\pi}$ and $\sigma_f^2(b_k)\le\frac{1+\delta}{4\pi}$ for every $k$.
\end{proposition}

\begin{theorem}[Orthogonality is free]\label{thm:bourgain}
Let $\delta>0$ and $S\in\SL$. There is an orthonormal basis $\{g_k\}$ of $\Ltwo$ such that
\[
\sup_k\dft_w(g_k)\le(1+\delta)\,s_w
\]
for every spread law $w$ for which $\Sigma_w$ is a multiple of $SS\tp$. Consequently, $\Phi_\ON(w)\le s_w$ for every spread law. For Gaussian laws with mean zero,
\[
\frac{s_w}{1+s_w}=\Phi_1(w)\le\Phi_\ON(w)\le s_w,
\]
and $\Phi_\ON(w_\epsilon)/\Phi_1(w_\epsilon)\to1$ as $\epsilon\to0$ for every regular law.
\end{theorem}

\begin{proof}
Let $\{b_k\}$ be Bourgain's basis for the given $\delta$, and let $g_k:=\mu(S)b_k$. Since $\mu(S)$ is unitary, $\{g_k\}$ is an orthonormal basis. Its covariance matrices are $C_{g_k}=SC_{b_k}S\tp$ by \cref{lem:covariance}(a). If $\Sigma_w=\sigma^2SS\tp$, then
\[
\Tr\big(\adj(C_{g_k})\Sigma_w\big)=\sigma^2\Tr\big(\adj(C_{b_k})\big)=\sigma^2\big(\sigma_t^2(b_k)+\sigma_f^2(b_k)\big)\le\sigma^2\,\frac{1+\delta}{2\pi}.
\]
\Cref{thm:second-order}(a) and $s_w=2\pi\sigma^2$ give $\dft_w(g_k)\le(1+\delta)s_w$. The other statements follow from \cref{prop:benchmark,prop:general-single}.
\end{proof}

\Cref{thm:bourgain} means that a fully loaded orthonormal basis can operate at the limit that the uncertainty principle sets for a single pulse. For a Gaussian law, no pulse can have an SIR above $1/s$, and there are orthonormal bases in which every symbol has an SIR of at least $\frac1{(1+\delta)s}-1$. The basis only has to be adapted to the shape of the scattering function. It depends neither on the size of the spread nor on any other detail of the channel.

Bourgain's basis is not a practical design. Its elements are not shifted copies of a few pulses, and by results of Gr\"ochenig and Malinnikova \cite{GrochenigMalinnikova2013}, they cannot be localized much better than with finite variance. The value of the theorem is conceptual. It tells us that the loss of multicarrier systems at critical density is not caused by orthogonality. The next section identifies the true cause.

\section{The price of lattice structure}\label{sec:lattice}

\subsection{Periodic orthonormal bases}

Let $\Lambda$ be a lattice, and suppose that $\{\pi(\lambda)g_n:\lambda\in\Lambda,\ 1\le n\le N\}$ is an orthonormal basis of $\Ltwo$. The density theorem \cite{Heil2007} says that the covolume of $\Lambda$ is then equal to $N$: there is one pulse per unit area. In fact, every orthonormal basis that is invariant (up to phase factors) under the shifts of a lattice has this form, because no shift maps a pulse to a multiple of itself by \cref{prop:no-eigen}. Periodic orthonormal bases are therefore exactly the orthonormal bases with lattice structure. The class is large. It contains
\begin{itemize}
\item all single-pulse multicarrier systems at critical density, with rectangular, hexagonal, or any other lattice;
\item their versions with chirped pulses, as in chirp-based multicarrier modulation, since a chirp only shears the lattice (\cref{lem:metaplectic});
\item all schemes with $N$ different pulses that are repeated periodically, where $N$ can be as large as we like.
\end{itemize}

\subsection{The sharp price}

The following theorem is the main result of the paper. The upper bound is attained by one explicit pulse. Let $\cZ g(x,\omega)=\sum_{k\in\Z}g(x-k)\e^{2\pi\ii k\omega}$ be the Zak transform, and let
\begin{equation}\label{eq:vperp}
\vperp:=\cZ^{-1}\Big(\frac{\cZ\vphi}{\abs{\cZ\vphi}}\Big)
\end{equation}
be the \emph{Zak-normalized Gaussian}. It generates an orthonormal basis for the lattice $\Z^2$, and it is shown in \cref{fig:vortex}(b). For a spread law with $\Sigma_w=\sigma^2SS\tp$ as in \eqref{eq:sigma}, the pulse $\mu(S)\vperp$ generates an orthonormal basis for the lattice $S\Z^2$, which is matched to the channel.

\begin{theorem}[The price of lattice structure]\label{thm:price}
There is a universal constant $C$ such that the following holds.
\begin{enumerate}[(a)]
\item Let $w$ be the Gaussian law with mean zero and normalized spread $s\in(0,1]$. For every $N\ge1$ and every periodic orthonormal basis with $N$ pulses $g_1,\dots,g_N$ per period,
\begin{equation}\label{eq:price-lower}
\frac1N\sum_{n=1}^N\dft_w(g_n)\ \ge\ s\Big(\frac12\log\frac1s-\log N-C\Big).
\end{equation}
\item For every spread law $w$ with $s=s_w\in(0,1]$ and $\Sigma_w=\sigma^2SS\tp$,
\begin{equation}\label{eq:price-upper}
\dft_w(\mu(S)\vperp)\ \le\ s\Big(\frac12\log\frac1s+C\Big).
\end{equation}
\end{enumerate}
In particular, for Gaussian laws with mean zero,
\[
s\Big(\frac12\log\frac1s-\log N-C\Big)\le\Phi_\lat^{(N)}(w)\le s\Big(\frac12\log\frac1s+C\Big).
\]
For a regular law $w$ with $\kappa_ws_w\le1$, the same holds if $C$ is replaced by $C+\frac12\log\kappa_w$ in the lower bound.
\end{theorem}

The lower bound is proved in \cref{sec:proof}, and the upper bound is proved in \cref{app:zng}. The last statement follows from part (a) and \cref{lem:domination}, since
\[
\frac1{\kappa_w}\cdot\kappa_ws\Big(\frac12\log\frac1{\kappa_ws}-\log N-C\Big)=s\Big(\frac12\log\frac1s-\log N-C-\frac12\log\kappa_w\Big).
\]

\Cref{thm:bourgain,thm:price} together answer the question from the introduction. For small $s$, the best orthonormal basis has deficit $s$, and the best basis with a fixed number of pulses per period has deficit $\frac12s\log\frac1s$, up to relative errors that vanish. The gap between them is entirely due to the lattice. We make four comments.

\emph{Sharpness.} The classical Balian-Low theorem and \cref{thm:second-order}(c) imply that, for a given orthonormal Gabor basis, the ratio of the deficit to the normalized spread tends to infinity when the spread vanishes. \Cref{thm:price} replaces this statement by the rate $\frac12\log\frac1s$, and it shows that the best possible rate is the same for all lattices. For one pulse per period, the error is at most $Cs$. The result can also be stated without a channel.

\begin{corollary}[Sharp Balian-Low theorem]\label{cor:BLT}
There is a universal constant $C$ such that, for all $R\ge1$ and for every periodic orthonormal basis with $N$ pulses per period,
\begin{equation}\label{eq:BLT}
\frac1N\sum_{n=1}^N\int_{\R^2}\min\{\abs z^2,R^2\}\,\abs{A_{g_n}(z)}^2\,\dd z\ \ge\ \frac1\pi\big(\log R-\log N-C\big).
\end{equation}
For $N=1$ and the pulse $\vperp$, the left side is at most $\frac1\pi(\log R+C)$.
\end{corollary}

\begin{proof}
Let $w$ be the isotropic Gaussian law with $s=1/(\pi R^2)$. Then $\psi_w(\xi)=1-\e^{-\abs\xi^2/R^2}$, and \cref{lem:dual} gives $\dft_w(g)=\int(1-\e^{-\abs z^2/R^2})\abs{A_g(z)}^2\,\dd z$. Since $1-\e^{-y}\le\min\{y,1\}$, the integral in \eqref{eq:BLT} is at least $R^2\dft_w(g_n)$, and \eqref{eq:price-lower} gives the lower bound. The upper bound follows in the same way from the estimate of $\E\min\{Y,2\}$ in the proof of \cref{thm:price}(b).
\end{proof}

The classical theorem says that the second moment of $\abs{A_g}^2$ is infinite. The corollary says that this moment grows at least like $\frac1\pi\log R$ if it is cut off at the distance $R$, and that this rate is optimal.

\emph{More pulses do not help, unless there are very many.} One could hope to avoid the lattice price by using a small set of well-designed pulses. The theorem shows that this is not possible.

\begin{corollary}\label{cor:pulses}
Let $K>0$. If every pulse of a periodic orthonormal basis has deficit at most $Ks$ in a Gaussian channel with normalized spread $s$, then the number of pulses per period satisfies $N\ge\e^{-K-C}s^{-1/2}$.
\end{corollary}

The required number of pulses grows like $s^{-1/2}$ when the spread vanishes. We also searched numerically for good bases with $N=2$ and $N=4$ pulses, and we found none that is better than the best single pulse (\cref{sec:numerics}).

\emph{Average and worst case.} The lower bound holds for the average over the $N$ pulses, and therefore also for the worst pulse. The upper bound holds for every pulse of the basis.

\emph{Practical size.} The factor $\frac12\log\frac1s$ is moderate. For the channel with $\sigma_\tau=1\,\mu$s and $\sigma_\nu=100$\,Hz, the single-pulse limit is an SIR of $32.0$\,dB, and the Zak-normalized Gaussian achieves $25.9$\,dB. The loss of $6$\,dB is the price of the lattice. In our numerical experiments, no other pulse or lattice recovered a noticeable part of it.

\subsection{Which lattice is best?}\label{subsec:geometry}

Since the leading term is the same for all lattices, the geometry can only matter in the next term. For the Zak-normalized Gaussian, we can compute this term exactly. Let $\Lambda$ be a lattice with covolume one. We use coordinates in which the channel is isotropic, i.e., we replace $\Lambda$ by $\Lambda_0:=S^{-1}\Lambda$. Let $(a_1,a_2)$ be a basis of $\Lambda_0$ with positive orientation, and identify the time-frequency plane with $\C$. The number $\mathsf m:=a_2/a_1$ has a positive imaginary part, and it describes the shape of the lattice: $\mathsf m=\ii$ is the square lattice, and $\mathsf m=\e^{\ii\pi/3}$ is the hexagonal lattice. Let $\eta(\mathsf m)=\e^{\pi\ii\mathsf m/12}\prod_{n\ge1}(1-\e^{2\pi\ii n\mathsf m})$ be the Dedekind eta function, and let $\gamma_{\mathrm E}=0.5772\ldots$ be Euler's constant.

Every lattice has its own Zak-normalized Gaussian $g_\Lambda$. It is obtained as follows. Write $\Lambda=B\Z^2$ with $B\in\SL$, and normalize the Zak transform of $f:=\mu(B)^{-1}\mu(S)\vphi$, which is again a Gaussian pulse:
\begin{equation}\label{eq:gLambda}
g_\Lambda:=\mu(B)\,\cZ^{-1}\Big(\frac{\cZ f}{\abs{\cZ f}}\Big).
\end{equation}

\begin{theorem}[The geometry of the lattice]\label{thm:geometry}
Let $\Lambda$ be a lattice with covolume one, let $w$ range over Gaussian laws with mean zero and $\Sigma_w=\frac{s}{2\pi}SS\tp$ for a fixed $S\in\SL$, and let $\mathsf m$ be the shape of $S^{-1}\Lambda$. As $s\to0$,
\begin{equation}\label{eq:geometry}
\dft_w(g_\Lambda)=s\Big(\frac12\log\frac1s+\kappa(\mathsf m)+o(1)\Big),
\end{equation}
where
\[
\kappa(\mathsf m):=\frac{\gamma_{\mathrm E}-1+\log(4/\pi)}2-\log\Big(\sqrt{\Imag\mathsf m}\;\abs{\eta(\mathsf m)}^2\Big).
\]
The function $\kappa$ is smallest for the hexagonal lattice. The values are $\kappa=0.4261$ for the hexagonal lattice and $\kappa=0.4367$ for the square lattice.
\end{theorem}

The proof is given in \cref{app:zng}. The last term in $\kappa$ is well known. It is the energy of a periodic arrangement of vortices, and it also explains why vortices in superconductors prefer a hexagonal pattern to all other lattices \cite{SandierSerfaty2012}. In our problem, the preference for the hexagonal lattice is real but weak: the difference between the two lattices is $0.011\,s$, which is $0.2\%$ of the deficit for $s=10^{-4}$. What matters is that the lattice is matched to the shape of the scattering function. A mismatch costs much more. For example, a rectangular lattice with aspect ratio $2$ in isotropic coordinates has $\kappa=0.6100$, and $\kappa(\mathsf m)$ grows like $\frac\pi6\Imag\mathsf m$ for elongated lattices.

\subsection{Comparison: OFDM without cyclic prefix}

The rectangular pulse $g_T:=T^{-1/2}\ind_{[0,T)}$ generates an orthonormal basis for the lattice $T\Z\times T^{-1}\Z$. This is OFDM with symbol length $T$, subcarrier spacing $1/T$, and no cyclic prefix. A direct computation gives
\begin{equation}\label{eq:AF-rect}
\abs{A_{g_T}(\tau,\nu)}=\Big(1-\frac{\abs\tau}T\Big)\,\Big|\sinc\Big(\pi\nu T\Big(1-\frac{\abs\tau}T\Big)\Big)\Big|\quad(\abs\tau<T),\qquad\sinc y:=\frac{\sin y}y,
\end{equation}
and $A_{g_T}(\tau,\nu)=0$ for $\abs\tau\ge T$. For small shifts, $1-\abs{A_{g_T}}^2\approx2\abs\tau/T+\pi^2\nu^2T^2/3$. The loss is linear in the delay, because the pulse has a jump, and it is quadratic in the Doppler shift. The best symbol length balances the two.

\begin{proposition}\label{prop:rect}
Let $w$ be the Gaussian law with mean zero and covariance matrix $\sigma^2I$, and let $s=2\pi\sigma^2$. Then
\[
\min_{T>0}\dft_w(g_T)=\Big(\frac9{2\pi}\Big)^{1/3}s^{2/3}\big(1+O(s^{2/3})\big)\qquad(s\to0),
\]
and the best symbol length satisfies $T\sim\big(3\sqrt{2/\pi}/(\pi^2\sigma)\big)^{1/3}$.
\end{proposition}

The proof is given in \cref{app:rect}. The deficit of rectangular pulses is larger than the single-pulse limit by a factor of the order $s^{-1/3}$, while the best lattice design only loses a logarithm. A cyclic prefix removes most of the loss that is caused by delays, but it is a form of excess bandwidth, which we discuss in \cref{sec:excess}.

\section{Proof of the lower bound}\label{sec:proof}

In this section, we prove \cref{thm:price}(a). We first give an overview. The letter $C$ denotes universal constants that can change from line to line. They do not depend on $s$, on $N$, on the lattice, or on the pulses.

\subsection{Overview and reductions}

By \eqref{eq:covariance}, we can replace the pulses $g_n$ by $\mu(S)^{-1}g_n$ and the lattice $\Lambda$ by $S^{-1}\Lambda$. Hence, we assume from now on that $w$ is the isotropic Gaussian law with covariance matrix $\sigma^2I$, and $s=2\pi\sigma^2\le1$. We write $\dft_n:=\dft_w(g_n)$. The proof has three steps.
\begin{enumerate}[1.]
\item \emph{Centering.} The deficit $\dft_n$ does not change when the pulse is shifted. We show that a suitable shift turns $\dft_n$ into the mean squared distance between the pulse and its randomly shifted copies, up to an error of the order $\dft_n^2$.
\item \emph{Reduction to a vortex problem.} We use the Zak transform to describe the $N$ pulses by one function $H$ on the time-frequency plane whose values are unitary $N\times N$ matrices. After a small amount of smoothing, the deficit is bounded from below by an energy that penalizes the gradient of the smoothed function $u$ and its distance from the unitary matrices. This is the Ginzburg-Landau energy from the theory of superconductivity.
\item \emph{Energy of a vortex.} The lattice forces $\det u$ to turn once around each cell. We show that this costs at least the energy $2\pi\log\frac1\varepsilon-C$, up to a term that depends on $N$, where $\varepsilon\approx\sqrt{s/\pi}$ is the width of the smoothing.
\end{enumerate}

Two simple reductions will be useful. Let $\mathcal L:=\frac12\log\frac1s-\log N$, and let $D_0\in(0,1)$ be the universal constant of \cref{lem:centering} below. We choose $\mathcal L_0\ge1$ such that $\mathcal L_0\e^{-2\mathcal L_0}\le D_0$. If $\mathcal L\le\mathcal L_0$, then \eqref{eq:price-lower} is true for $C\ge\mathcal L_0$, because the right side is not positive. If $\frac1N\sum_n\dft_n\ge s\mathcal L$, then \eqref{eq:price-lower} is also true. We can therefore assume that $\mathcal L>\mathcal L_0$ and $\sum_n\dft_n<Ns\mathcal L$. Since $Ns=\e^{-2\mathcal L}/N\le\e^{-2\mathcal L}$, this implies
\begin{equation}\label{eq:reductions}
\sum_{n=1}^N\dft_n\le\mathcal L\,\e^{-2\mathcal L}\le D_0\qquad\text{and}\qquad\frac1N\sum_{n=1}^N\dft_n^2\le\frac1N(Ns\mathcal L)^2=s\cdot Ns\,\mathcal L^2\le s\,\mathcal L^2\e^{-2\mathcal L}\le s .
\end{equation}

\subsection{Step 1: Centering}

For a unit-norm $f$, we have $\norm{\pi(z)f-f}^2=2-2\Real A_f(z)$. If the ambiguity function were real and close to one, this would be approximately equal to $1-\abs{A_f(z)}^2$. The next lemma shows that this is true on average if the pulse is centered.

\begin{lemma}[Centering]\label{lem:centering}
There are universal constants $D_0\in(0,1)$ and $C_0$ with the following property. Let $w$ be the isotropic Gaussian law with $s\le1$, and let $g$ be a unit-norm pulse with $\dft_w(g)\le D_0$. Then there is a shift $c\in\R^2$ such that $f:=\pi(c)g$ satisfies
\[
\int_{\R^2}\norm{\pi(z)f-f}^2\,\dd w(z)\ \le\ \dft_w(g)+C_0\,\dft_w(g)^2 .
\]
\end{lemma}

\begin{proof}
Let $\dft:=\dft_w(g)$, and note that $\dft\ge s/(1+s)\ge s/2$ by \cref{prop:benchmark}.

\emph{A bound for the modulus.} Let $\delta(z):=(1-\abs{A_g(z)}^2)^{1/2}$. This is the operator norm of the difference between the orthogonal projections onto $g$ and onto $\pi(z)g$. Hence, $\delta(z+z')\le\delta(z)+\delta(z')$ and $\delta(-z)=\delta(z)$. By definition, $\int\delta^2\,\dd w=\dft$. For $\abs z\le\sigma$, we average the inequality $\delta(z)^2\le2\delta(z')^2+2\delta(z-z')^2$ over $z'$ in the disc of radius $\sigma$ around the origin. Both $z'$ and $z-z'$ stay in the disc of radius $2\sigma$, where the density of $w$ is at least $\e^{-2}/(2\pi\sigma^2)$. This gives $\delta(z)^2\le C\dft$ for $\abs z\le\sigma$, and by the triangle inequality $\delta(z)^2\le C\dft$ for $\abs z\le4\sigma$. In particular, $A_g(z)\neq0$ for $\abs z\le4\sigma$ if $D_0$ is small.

\emph{The phase is almost linear.} For $\abs z\le4\sigma$, write $A_g(z)=\abs{A_g(z)}\e^{\ii\theta(z)}$ with a continuous function $\theta$ and $\theta(0)=0$. Then $\norm{\pi(z)g-\e^{-\ii\theta(z)}g}^2=2-2\abs{A_g(z)}\le2\delta(z)^2\le C\dft$. We apply this to $z$, $z'$, and $z+z'$ with $\abs z,\abs{z'}\le2\sigma$, and use $\pi(z)\pi(z')=\e^{\pi\ii\sy z{z'}}\pi(z+z')$ with $\pi\abs{\sy z{z'}}\le4\pi\sigma^2=2s\le4\dft$. This gives $\abs{\e^{\ii\theta(z)}\e^{\ii\theta(z')}-\e^{\ii\theta(z+z')}}\le C\sqrt\dft$, and by continuity
\begin{equation}\label{eq:almost-additive}
\abs{\theta(z)+\theta(z')-\theta(z+z')}\le C\sqrt\dft\qquad\text{for }\abs z,\abs{z'}\le2\sigma .
\end{equation}
An almost additive function is close to a linear function. More precisely, if a continuous function $h$ satisfies $\abs{h(z)+h(z')-h(z+z')}\le\varrho$ for $\abs z,\abs{z'}\le2\sigma$, then there is a vector $b$ with
\begin{equation}\label{eq:hyers}
\abs{h(z)-b\cdot z}\le11\varrho\qquad\text{for }\abs z\le2\sigma .
\end{equation}
To see this, choose $b$ such that $h_0(z):=h(z)-b\cdot z$ vanishes at $z=2\sigma e_1$ and at $z=2\sigma e_2$, where $e_1,e_2$ are the unit vectors. Let $M$ be the maximum of $\abs{h_0(te_1)}$ over $0\le t\le2\sigma$, attained at $t_0$. If $t_0\le\sigma$, then $M\ge\abs{h_0(2t_0e_1)}\ge2M-\varrho$, so $M\le\varrho$. If $t_0>\sigma$, then $\abs{h_0((2\sigma-t_0)e_1)}\ge M-\varrho$ because $h_0(2\sigma e_1)=0$, and doubling the argument gives $M\ge2(M-\varrho)-\varrho$, so $M\le3\varrho$. Negative multiples of $e_1$ cost at most $2\varrho$ more, the same holds for $e_2$, and adding the two components costs one more $\varrho$.

By \cref{lem:basic}(c), replacing $g$ by $\pi(c)g$ multiplies $A_g(z)$ by $\e^{-2\pi\ii\sy zc}$. We can choose $c$ such that this removes the linear part of $\theta$. After this first shift, we have a pulse $f_1$ whose ambiguity function has a phase of size at most $C\sqrt\dft$ for $\abs z\le2\sigma$. Therefore,
\begin{equation}\label{eq:real-part}
1-\Real A_{f_1}(z)\le C\dft\quad\text{and}\quad\norm{\pi(z)f_1-f_1}^2\le C\dft\qquad\text{for }\abs z\le2\sigma .
\end{equation}

\emph{The imaginary part.} Let $h_z:=\pi(z)f_1-f_1$. Expanding $\ip{f_1}{\pi(z)\pi(z')f_1}=\ip{\pi(-z)f_1}{\pi(z')f_1}$ gives
\[
\e^{-\pi\ii\sy z{z'}}A_{f_1}(z+z')=A_{f_1}(z)+A_{f_1}(z')-1+\ip{h_{-z}}{h_{z'}} .
\]
By \eqref{eq:real-part}, the last term is at most $C\dft$ for $\abs z,\abs{z'}\le2\sigma$, and the phase factor on the left side contributes at most $2s\le4\dft$. Hence, $\Imag A_{f_1}$ satisfies the assumption of \eqref{eq:hyers} with $\varrho=C\dft$, and there is a vector $b$ with $\abs{\Imag A_{f_1}(z)-b\cdot z}\le C\dft$ for $\abs z\le2\sigma$. Since $\abs{\Imag A_{f_1}}\le C\sqrt\dft$, we also have $\abs b\sigma\le C\sqrt\dft$. We remove this linear part by a second shift and obtain a pulse $f$ with $A_f(z)=\e^{-\ii b\cdot z}A_{f_1}(z)$. A Taylor expansion shows that
\begin{equation}\label{eq:one-minus-A}
\abs{1-A_f(z)}\le C\dft\qquad\text{for }\abs z\le2\sigma .
\end{equation}

\emph{Large shifts.} Since $\pi(z)=\pi(z/k)^k$, we have $\norm{\pi(z)f-f}\le k\norm{\pi(z/k)f-f}$, and therefore $1-\Real A_f(z)\le C\dft\,(1+\abs z/\sigma)^2$ for all $z$. The expansion above with $z=z'$ gives $\abs{\Imag A_f(2z)-2\Imag A_f(z)}\le\norm{\pi(z)f-f}\,\norm{\pi(-z)f-f}\le C\dft(1+\abs z/\sigma)^2$. By induction over dyadic discs, $\abs{\Imag A_f(z)}\le C\dft(1+\abs z/\sigma)^2$ for all $z$. Together,
\[
\int\abs{1-A_f}^2\,\dd w\le C\dft^2\int\Big(1+\frac{\abs z}\sigma\Big)^4\dd w(z)\le C_0\dft^2 .
\]
The identity $2-2\Real A_f=(1-\abs{A_f}^2)+\abs{1-A_f}^2$ completes the proof.
\end{proof}

\subsection{Step 2: Reduction to a vortex problem}

\subsubsection*{The matrix-valued Zak transform}

We first describe the pulses by functions on the time-frequency plane. For $f\in\Ltwo$, let
\begin{equation}\label{eq:zak-sym}
\cZ_0f(q):=\e^{-\pi\ii q_1q_2}\sum_{k\in\Z}f(q_1-k)\,\e^{2\pi\ii kq_2},\qquad q=(q_1,q_2)\tp\in\R^2 .
\end{equation}
This is the usual Zak transform up to a phase factor that makes the formulas symmetric. It satisfies $\norm f^2=\int_{[0,1]^2}\abs{\cZ_0f}^2\dd q$ \cite[Ch.~8]{Grochenig2001}, and a direct computation gives
\begin{equation}\label{eq:zak-rules}
\cZ_0(\pi(z)f)(q)=\e^{\pi\ii\sy zq}\cZ_0f(q-z),\qquad \cZ_0f(q+k)=(-1)^{k_1k_2}\e^{\pi\ii\sy qk}\cZ_0f(q)\quad(k\in\Z^2).
\end{equation}

Let $\Lambda$ be a lattice with covolume $N$. We can write $\Lambda=B(\Z\times N\Z)$ with $B\in\SL$. The lattice $\Lambda^\circ:=\frac1N\Lambda$ consists of all $z$ for which $\sy z\lambda\in\Z$ for every $\lambda\in\Lambda$. Its covolume is $1/N$. Let $\mu_j:=B(j/N,0)\tp$ for $j=0,\dots,N-1$. For $g\in\Ltwo$, we define a function $\cX g\colon\R^2\to\C^{N}$ whose values are row vectors with the entries
\[
(\cX g)_j(p):=N^{-1/2}\,\e^{-\pi\ii\sy p{\mu_j}}\,\cZ_0\big(\mu(B)^{-1}g\big)\big(B^{-1}(p+\mu_j)\big),\qquad j=0,\dots,N-1 .
\]

\begin{lemma}\label{lem:matrix-zak}
\begin{enumerate}[(a)]
\item $\norm g^2=N\int_{\R^2/\Lambda^\circ}\abs{\cX g(p)}^2\,\dd p$, and $\cX(\pi(z)g)(p)=\e^{\pi\ii\sy zp}\,\cX g(p-z)$ for $z\in\R^2$.
\item For every $\gamma\in\Lambda^\circ$, there is a unitary matrix $R_\gamma$ such that $\cX g(p+\gamma)=\e^{\pi\ii\sy p\gamma}\cX g(p)R_\gamma$ for all $g$ and $p$. If $\gamma\in\Lambda$, then $R_\gamma=I$ or $R_\gamma=-I$.
\item The system $\{\pi(\lambda)g_n:\lambda\in\Lambda,\ n\le N\}$ is orthonormal if and only if the $N\times N$ matrix $\mathbf X(p)$ with the rows $\cX g_1(p),\dots,\cX g_N(p)$ is unitary for almost every $p$.
\end{enumerate}
\end{lemma}

\begin{proof}
Let $\Lambda_1:=B\Z^2$ and $Gg(p):=\cZ_0(\mu(B)^{-1}g)(B^{-1}p)$. Since $\sy{Bz}{Bz'}=\sy z{z'}$, \cref{lem:metaplectic} and \eqref{eq:zak-rules} give $G(\pi(z)g)(p)=\e^{\pi\ii\sy zp}Gg(p-z)$ and $Gg(p+k)=\pm\e^{\pi\ii\sy pk}Gg(p)$ for $k\in\Lambda_1$, where the sign depends only on $k$. Note that $\Lambda\subset\Lambda_1\subset\Lambda^\circ$ and that $\mu_0,\dots,\mu_{N-1}$ represent the cosets of $\Lambda_1$ in $\Lambda^\circ$.

(a) The first identity holds because the translates by $\mu_j$ of a period of $\Lambda^\circ$ form a period of $\Lambda_1$. In the second identity, the phase factors $\e^{-\pi\ii\sy p{\mu_j}}\e^{\pi\ii\sy z{p+\mu_j}}=\e^{\pi\ii\sy zp}\e^{-\pi\ii\sy{p-z}{\mu_j}}$ match.

(b) For $\gamma\in\Lambda^\circ$, write $\gamma+\mu_j=\mu_{j'}+k$ with $k\in\Lambda_1$. The rule for $Gg(p+\mu_{j'}+k)$ shows that $(\cX g)_j(p+\gamma)$ is equal to $\e^{\pi\ii\sy p\gamma}(\cX g)_{j'}(p)$ times a phase factor that depends only on $j$ and $\gamma$. Hence, $R_\gamma$ is a permutation matrix multiplied by phase factors. If $\gamma\in\Lambda$, then $j'=j$ and $k=\gamma$, and the phase factor is $\pm\e^{2\pi\ii\sy{\mu_j}\gamma}=\pm1$, because $\sy{\mu_j}\gamma\in\Z$.

(c) For $\lambda\in\Lambda$, the two rules for $G$ give $G(\pi(\lambda)g)(p)=\pm\e^{2\pi\ii\sy\lambda p}Gg(p)$. Therefore,
\[
\ip{\pi(\lambda)g_m}{g_n}=\pm\int_{\R^2/\Lambda_1}\e^{2\pi\ii\sy\lambda p}\,Gg_m\overline{Gg_n}\,\dd p=\pm N\int_{\R^2/\Lambda^\circ}\e^{2\pi\ii\sy\lambda p}\,\big(\mathbf X\mathbf X^*\big)_{mn}(p)\,\dd p .
\]
The functions $\e^{2\pi\ii\sy\lambda p}$ with $\lambda\in\Lambda$ are all characters of the torus $\R^2/\Lambda^\circ$, whose area is $1/N$. The system is orthonormal if and only if the Fourier coefficients of $\mathbf X\mathbf X^*$ are those of the constant function $I$.
\end{proof}

Part (a) says that a shift of the pulse by $z$ acts on $\cX g$ by the operator
\begin{equation}\label{eq:magnetic-shift}
(\mathcal T_zF)(p):=\e^{\pi\ii\sy zp}F(p-z).
\end{equation}
In physics, this is a translation in a constant magnetic field. For smooth $F$, we have $\mathcal T_zF=F-z\cdot\nabla_{\!A}F+O(\abs z^2)$ with
\begin{equation}\label{eq:covariant}
\nabla_{\!A}:=\nabla-\ii A,\qquad A(p):=\pi(-p_2,p_1)\tp,\qquad \partial_1A_2-\partial_2A_1=2\pi .
\end{equation}

\subsubsection*{The centered field}

Let $\{\pi(\lambda)g_n\}$ be the given periodic orthonormal basis, and let $\mathbf X$ be the unitary matrix field of \cref{lem:matrix-zak}(c). By \eqref{eq:reductions}, every $\dft_n$ is at most $D_0$, so \cref{lem:centering} provides shifts $c_1,\dots,c_N$. We define
\[
H(p):=\diag\big(\e^{-2\pi\ii\sy p{c_1}},\dots,\e^{-2\pi\ii\sy p{c_N}}\big)\,\mathbf X(p).
\]
This matrix is also unitary for almost every $p$. The composition rule \eqref{eq:CCR} gives $\norm{\pi(z)\pi(c)g-\pi(c)g}=\norm{\e^{2\pi\ii\sy zc}\pi(z)g-g}$. Together with \cref{lem:matrix-zak}(a), this shows that the row $h_n$ of $H$ satisfies
\[
\norm{\pi(z)\pi(c_n)g_n-\pi(c_n)g_n}^2=N\int_{\R^2/\Lambda^\circ}\abs{h_n(p)-(\mathcal T_zh_n)(p)}^2\,\dd p .
\]
We sum over $n$, integrate with respect to $w$, and use \cref{lem:centering}. The result is
\begin{equation}\label{eq:nonlocal}
\sum_{n=1}^N\big(\dft_n+C_0\dft_n^2\big)\ \ge\ N\int_{\R^2}\int_{\R^2/\Lambda^\circ}\norm{H(p)-(\mathcal T_zH)(p)}_{\mathrm F}^2\,\dd p\,\dd w(z).
\end{equation}

\subsubsection*{Smoothing}

The right side of \eqref{eq:nonlocal} is a mean squared difference of $H$ over random steps of size $\sigma$. We compare it with the energy of a smoothed version of $H$. The comparison is an inequality for the harmonic oscillator
\[
\Ham:=\pi(X^2+D^2),
\]
whose eigenvalues are $m+\frac12$ with $m=0,1,2,\dots$, and whose eigenfunctions are the Hermite functions $\vphi_m$ with $\vphi_0=\vphi$. We write $\norm{\nabla f}^2:=4\pi^2(\norm{Xf}^2+\norm{Df}^2)=4\pi\ip{\Ham f}f$.

\begin{lemma}[Spectral inequality]\label{lem:spectral}
Let $w$ be the isotropic Gaussian law with $s\in(0,1]$, and define $\beta>0$ by $\tanh\frac\beta2=\frac s2$. Let $\cS:=\e^{-\beta\Ham/2}$. For every unit-norm $f\in\Ltwo$,
\[
\int_{\R^2}\norm{\pi(z)f-f}^2\,\dd w(z)\ \ge\ \frac s{2\pi}\Big(\norm{\nabla\cS f}^2+\frac{4\pi}\beta\norm{f-\cS f}^2\Big)-s^2 .
\]
Moreover, $\cS=\int k(z)\pi(z)\,\dd z$, where $k$ is $1/\cosh(\beta/4)$ times the density of the Gaussian law with mean zero and covariance matrix $\frac1\pi\tanh(\frac\beta4)I$.
\end{lemma}

\begin{proof}
Let $T:=\int\pi(z)\,\dd w(z)$. The Hermite functions satisfy $\ip{\vphi_m}{\pi(z)\vphi_m}=\e^{-\pi\abs z^2/2}L_m(\pi\abs z^2)$ with the Laguerre polynomials $L_m$ \cite[Ch.~1]{Folland1989}, and $T$ is diagonal in this basis, because $w$ is invariant under rotations. Under $w$, the variable $\pi\abs z^2$ is exponentially distributed with mean $s$. Therefore, the eigenvalues of $T$ are
\[
\frac1s\int_0^\infty\e^{-\left(\frac12+\frac1s\right)y}L_m(y)\,\dd y=\frac1{1+\frac s2}\Big(\frac{1-\frac s2}{1+\frac s2}\Big)^m=\cosh\big(\tfrac\beta2\big)\,\e^{-\beta(m+1/2)} .
\]
Hence, $T=\cosh(\frac\beta2)\e^{-\beta\Ham}$. The same formula with $\beta/2$ instead of $\beta$ gives the representation of $\cS$.

We have $\int\norm{\pi(z)f-f}^2\dd w=2\ip{(I-T)f}f$. It remains to compare the eigenvalues of the operators on both sides. Let $y=\beta(m+\frac12)$. The elementary inequality
\begin{equation}\label{eq:magic}
1-\e^{-y}\ \ge\ y\,\e^{-y}+\big(1-\e^{-y/2}\big)^2\qquad(y\ge0)
\end{equation}
is equivalent to $\e^{y/2}\ge1+\frac y2$. Since $2(\cosh\frac\beta2-1)\le s^2$ for $s\le1$, we obtain
\[
2\big(1-\cosh(\tfrac\beta2)\e^{-y}\big)\ge2y\,\e^{-y}+2\big(1-\e^{-y/2}\big)^2-s^2 .
\]
The operators $\norm{\nabla\cS f}^2$ and $\norm{f-\cS f}^2$ have the eigenvalues $\frac{4\pi}\beta y\e^{-y}$ and $(1-\e^{-y/2})^2$. The right side is therefore $\frac\beta{2\pi}$ times the eigenvalue of the expression in brackets in the lemma, minus $s^2$. The claim follows because $\beta=2\operatorname{artanh}(s/2)\ge s$.
\end{proof}

We define the smoothed field and the length scale
\begin{equation}\label{eq:u-def}
u:=\int_{\R^2}k(z)\,\mathcal T_zH\,\dd z,\qquad\varepsilon:=\sqrt{\beta/\pi}.
\end{equation}
Since $s\le\beta\le1.1\,s$, the scale $\varepsilon$ is comparable to $\sqrt s$, and $\varepsilon^2\le s$.

\begin{proposition}[Reduction to a vortex energy]\label{prop:reduction}
The function $u\colon\R^2\to\C^{N\times N}$ is smooth, and it satisfies
\begin{enumerate}[(i)]
\item $\norm{u(p)}_{\mathrm{op}}\le1$, and $\norm{e\cdot\nabla_{\!A}u(p)}_{\mathrm{op}}\le C_1/\varepsilon$ for every unit vector $e\in\R^2$, where $C_1$ is a universal constant;
\item $u(p+\gamma)=\e^{\pi\ii\sy p\gamma}\,D_\gamma\,u(p)\,R_\gamma$ for $\gamma\in\Lambda^\circ$, where $D_\gamma:=\diag(\e^{-2\pi\ii\sy\gamma{c_n}})$ and $R_\gamma$ is the unitary matrix from \cref{lem:matrix-zak}(b).
\end{enumerate}
Moreover,
\begin{equation}\label{eq:reduction}
\frac1N\sum_{n=1}^N\big(\dft_n+C_0\dft_n^2\big)\ \ge\ \frac s{2\pi}\,\GL(u)-s^2,\qquad
\GL(u):=\int_{\R^2/\Lambda^\circ}\Big(\norm{\nabla_{\!A}u}_{\mathrm F}^2+\frac1{\varepsilon^2}\norm{I-u^*u}_{\mathrm F}^2\Big)\dd p .
\end{equation}
\end{proposition}

\begin{proof}
The operators $\mathcal T_z$ satisfy the same composition rule as $\pi(z)$. The bound $\norm u_{\mathrm{op}}\le1$ holds because $H$ is unitary and $\int k\le1$. For the derivative, we write $\mathcal T_hu=\int k(z)\e^{\pi\ii\sy hz}\mathcal T_{z+h}H\,\dd z=\int k(z-h)\e^{\pi\ii\sy hz}\mathcal T_zH\,\dd z$ and differentiate the kernel. This gives $\norm{e\cdot\nabla_{\!A}u}_{\mathrm{op}}\le\int(\abs{\nabla k(z)}+\pi\abs zk(z))\,\dd z\le C/\varepsilon$, since the variance of $k$ is comparable to $\varepsilon^2$. Property (ii) holds for $H$ by \cref{lem:matrix-zak}(b), and it is inherited by $u$, because $\e^{\pi\ii\sy z{p+\gamma}}\e^{\pi\ii\sy{p-z}\gamma}=\e^{\pi\ii\sy zp}\e^{\pi\ii\sy p\gamma}$.

To prove \eqref{eq:reduction}, we apply \cref{lem:spectral} to $f=\pi(c_n)g_n$. The row $h_n$ is related to $\cX f$ by $h_n(p)=\e^{\pi\ii\sy{c_n}p}\cX f(p+c_n)$. This map preserves norms on the torus and commutes with all operators $\mathcal T_z$. Hence, \cref{lem:matrix-zak}(a) translates $\norm{\nabla\cS f}^2$ and $\norm{f-\cS f}^2$ into $N$ times the integrals of $\norm{\nabla_{\!A}u_n}^2$ and $\abs{h_n-u_n}^2$ over $\R^2/\Lambda^\circ$, where $u_n$ is the row $n$ of $u$. We sum over $n$ and use \eqref{eq:nonlocal}:
\[
\sum_{n=1}^N\big(\dft_n+C_0\dft_n^2\big)\ge\frac{sN}{2\pi}\int_{\R^2/\Lambda^\circ}\Big(\norm{\nabla_{\!A}u}_{\mathrm F}^2+\frac{4\pi}\beta\norm{H-u}_{\mathrm F}^2\Big)\dd p-Ns^2 .
\]
Since $H^*H=I$, we have $I-u^*u=H^*(H-u)+(H-u)^*u$, and therefore $\norm{I-u^*u}_{\mathrm F}\le2\norm{H-u}_{\mathrm F}$. With $\frac{4\pi}\beta\cdot\frac14=\frac1{\varepsilon^2}$, this gives \eqref{eq:reduction}.
\end{proof}

The functional $\GL$ is the Ginzburg-Landau energy of a superconductor in a constant magnetic field, written for matrix-valued functions. The first term penalizes rapid changes of $u$. The second term forces $u$ to be close to a unitary matrix. For $N=1$, it forces $\abs u\approx1$.

\subsection{Step 3: The energy of a vortex}

It remains to bound $\GL(u)$ from below. This step no longer involves pulses or channels.

\begin{proposition}[Vortex energy]\label{prop:vortex}
Let $\Lambda$ be a lattice with covolume $N$, let $0<\varepsilon\le1$, and let $u\colon\R^2\to\C^{N\times N}$ be a smooth function with the properties (i) and (ii) of \cref{prop:reduction}. Then
\[
\GL(u)\ \ge\ 2\pi\log\frac1{N\varepsilon}-C .
\]
\end{proposition}

The idea is the one from \cref{subsec:mechanism}. The determinant of $u$ turns once around every cell. Where $u$ is close to unitary, a full turn costs at least $2\pi/r$ on a circle of radius $r$, and integration over the radius gives the logarithm. The difficulty is that $u$ can have many zeros of $\det u$, of both orientations, whose effects may cancel. We handle this with the method of growing discs, which is due to Sandier \cite{Sandier1998} and Jerrard \cite{Jerrard1999}. Since our setting has matrix values, a magnetic field, and lattices of arbitrary shape, we give a complete proof.

Let $\mathbb T:=\R^2/\Lambda^\circ$, let $v(p)\in[0,1]$ be the smallest singular value of $u(p)$, and let $\mathsf e:=\norm{\nabla_{\!A}u}_{\mathrm F}^2+\varepsilon^{-2}\norm{I-u^*u}_{\mathrm F}^2$ be the energy density. By property (ii), $v$ and $\mathsf e$ are functions on $\mathbb T$. The smallest singular value is a Lipschitz function of the matrix, and it does not change if the matrix is multiplied by a phase factor. Therefore,
\begin{equation}\label{eq:v-properties}
\abs{\nabla v}\le\sup_{\abs e=1}\norm{e\cdot\nabla_{\!A}u}_{\mathrm{op}}\le\min\Big\{\frac{C_1}\varepsilon,\ \norm{\nabla_{\!A}u}_{\mathrm F}\Big\},\qquad\norm{I-u^*u}_{\mathrm F}\ge1-v^2\ge1-v .
\end{equation}

\subsubsection*{(a) The total number of turns is one}

Let $B_1,\dots,B_m\subset\mathbb T$ be disjoint closed discs such that $v>0$ outside their interiors, and let $d_i\in\Z$ be the winding number of $\det u$ along $\partial B_i$. We claim that
\begin{equation}\label{eq:total-degree}
\sum_{i=1}^md_i=1 .
\end{equation}
Locally, write $\det u=\abs{\det u}\,\e^{\ii\vartheta}$. The vector field $\varpi:=\nabla\vartheta-NA$ is well defined on $\mathbb T$ outside the discs, because property (ii) shows that $\nabla\vartheta$ and $NA$ change by the same amount when $p$ is replaced by $p+\gamma$. Its curl is $-2\pi N$. We integrate over $\mathbb T\setminus\bigcup B_i$, whose area is $\frac1N-\sum_i\abs{B_i}$, and use Stokes' theorem:
\[
-2\pi N\Big(\frac1N-\sum_i\abs{B_i}\Big)=-\sum_i\oint_{\partial B_i}\varpi\cdot\dd\ell=-\sum_i\big(2\pi d_i-2\pi N\abs{B_i}\big),
\]
which is \eqref{eq:total-degree}.

\subsubsection*{(b) The energy on a circle}

\begin{lemma}\label{lem:circle}
Let $B$ be a disc of radius $r\in[\varepsilon,\frac14]$ with $v>\frac12$ on $\partial B$, and let $d$ be the winding number of $\det u$ along $\partial B$. For every real number $d'\in[0,\abs d]$,
\[
\int_{\partial B}\mathsf e\,\dd\ell\ \ge\ \frac{2\pi d'}r\Big(1-2\pi r^2-11\sqrt{\varepsilon d'/r}\Big).
\]
\end{lemma}

\begin{proof}
Let $\kappa:=\min_{\partial B}v\in(\frac12,1]$. We parametrize $\partial B$ by the angle $\theta$. The covariant derivative along the circle is $\frac1r(\partial_\theta-\ii\alpha(\theta))u$, where $\int_0^{2\pi}\alpha\,\dd\theta$ is the flux $2\pi\cdot\pi r^2$ through $B$. Multiplying $u$ by a periodic scalar phase factor, which does not change $d$, we can assume that $\alpha=\pi r^2$ is constant.

\emph{Angular energy.} Let $u=UQ$ be the polar decomposition with $U$ unitary and $Q\ge\kappa I$. Let $K:=U^*\partial_\theta U-\ii\alpha I$, which is skew-Hermitian. Then $U^*(\partial_\theta-\ii\alpha)u=KQ+\partial_\theta Q$. Since $\partial_\theta Q$ is Hermitian, the skew-Hermitian part of this matrix is $\frac12(KQ+QK)$. In a basis of eigenvectors of $Q$ with eigenvalues $q_i\ge\kappa$, its entries are $\frac12(q_i+q_j)K_{ij}$. Hence, $\norm{(\partial_\theta-\ii\alpha)u}_{\mathrm F}\ge\kappa\norm K_{\mathrm F}$.

Let $U(\theta)=\sum_k\hat U_k\e^{\ii k\theta}$ be the Fourier series of $U$. Since $\det U$ has winding number $d$,
\begin{align*}
d&=\frac1{2\pi\ii}\int_0^{2\pi}\tr(U^*\partial_\theta U)\,\dd\theta=\sum_{k\in\Z}k\,\norm{\hat U_k}_{\mathrm F}^2,\\
\int_0^{2\pi}\norm{\partial_\theta U}_{\mathrm F}^2\,\dd\theta&=2\pi\sum_{k\in\Z}k^2\norm{\hat U_k}_{\mathrm F}^2\ge2\pi\abs d .
\end{align*}
Therefore, $\int_0^{2\pi}\norm K_{\mathrm F}^2\dd\theta\ge\int_0^{2\pi}\norm{\partial_\theta U}_{\mathrm F}^2\dd\theta-4\pi\alpha\abs d\ge2\pi\abs d(1-2\pi r^2)$, and
\begin{equation}\label{eq:circle1}
\int_{\partial B}\norm{\nabla_{\!A}u}_{\mathrm F}^2\,\dd\ell\ \ge\ \kappa^2\,\frac{2\pi\abs d}r\,(1-2\pi r^2).
\end{equation}

\emph{Energy of a small singular value.} We also have
\begin{equation}\label{eq:circle2}
\int_{\partial B}\mathsf e\,\dd\ell\ge\frac{(1-\kappa)^2}{4\varepsilon} .
\end{equation}
To see this, start at a point of $\partial B$ with $v=\kappa$ and follow the circle for the length $\varepsilon\le2\pi r$. If $v\le\frac{1+\kappa}2$ on this arc, then the second part of the energy is at least $\varepsilon\cdot\varepsilon^{-2}(\frac{1-\kappa}2)^2$. Otherwise, $v$ increases by $\frac{1-\kappa}2$ over a length of at most $\varepsilon$, and the gradient part is at least $(\frac{1-\kappa}2)^2/\varepsilon$ by the Cauchy-Schwarz inequality. We used \eqref{eq:v-properties} in both cases.

\emph{Combination.} Let $m:=\frac{2\pi d'}r(1-2\pi r^2)$ and $x:=\sqrt{\varepsilon m}$. If $1-\kappa\ge2x$, then \eqref{eq:circle2} is at least $x^2/\varepsilon=m$. If $1-\kappa<2x$, then $\kappa^2\ge1-4x$, and \eqref{eq:circle1} is at least $m(1-4x)$. In both cases, the energy is at least $m(1-4x)$, and $4x\le4\sqrt{2\pi}\sqrt{\varepsilon d'/r}\le11\sqrt{\varepsilon d'/r}$.
\end{proof}

\subsubsection*{(c) The initial discs}

Let $a$ be the length of the shortest nonzero vector of $\Lambda$. The shortest nonzero vector of $\Lambda^\circ=\frac1N\Lambda$ has the length $\ell:=a/N$. By Hermite's inequality, $\ell^2\le\frac2{\sqrt3}\cdot\frac1N$, so $\ell\le1.08$. Discs of radius less than $\ell/2$ are embedded in $\mathbb T$. In this step and the next one, we show that
\begin{equation}\label{eq:growth-result}
\GL(u)\ge2\pi\log\frac\ell\varepsilon-C .
\end{equation}
This is trivial for $\varepsilon\ge\ell$, so let $\varepsilon<\ell$.

Let $S:=\{p\in\mathbb T:v(p)\le\frac12\}$. This set is not empty, because otherwise \eqref{eq:total-degree} with no discs would give $0=1$. Choose a maximal set of points $p_1,\dots,p_M\in S$ with mutual distances of at least $\varepsilon/2$. Let $c_2:=\min\{\frac14,\frac1{4C_1}\}$. By \eqref{eq:v-properties}, $v\le\frac34$ on the disc around $p_i$ with radius $c_2\varepsilon$. These discs are disjoint, and each of them contains at least the energy $c_3:=\pi c_2^2(\frac7{16})^2$. Hence,
\begin{equation}\label{eq:number-of-discs}
\GL(u)\ge c_3M .
\end{equation}
The discs with centers $p_i$ and radius $\varepsilon$ contain $S$ in their interiors. If two closed discs with radii $r_1,r_2$ intersect, then they are contained in a closed disc with radius $r_1+r_2$. We merge discs in this way until they are disjoint. The total radius $M\varepsilon$ does not change, and every disc has a radius of at least $\varepsilon$.

Let $K_0:=3872$. If $M\varepsilon>\ell/(9K_0)$, then \eqref{eq:number-of-discs} gives $\GL(u)\ge c\,\ell/\varepsilon$ with a universal constant $c>0$, and \eqref{eq:growth-result} follows. We can therefore assume that $M\varepsilon\le\ell/(9K_0)$.

\subsubsection*{(d) Growing discs}

We now let the discs grow. At the time $t\ge0$, all radii have been multiplied by $\e^t$. When two discs touch, we merge them as above and continue. The total radius at time $t$ is $R(t)=M\varepsilon\e^t$, and every disc has a radius of at least $\varepsilon\e^t$. We stop at the time $t_1$ with $R(t_1)=\ell/9$. Then $R(t)\le\frac18$ for all $t\le t_1$, and all discs are embedded in $\mathbb T$.

Let $B_i(t)$ be the discs at time $t$, with radii $r_i$ and winding numbers $d_i$. The energy that the growing discs collect per unit time is
\[
Y(t):=\sum_ir_i\int_{\partial B_i(t)}\mathsf e\,\dd\ell .
\]
We claim that, for $\e^t\ge K_0$,
\begin{equation}\label{eq:Y}
Y(t)\ge2\pi\big(1-2\pi R(t)^2-11\,\e^{-t/2}\big).
\end{equation}
By \eqref{eq:total-degree}, $\sum_i\abs{d_i}\ge1$. If $\sum_i\abs{d_i}=1$, then exactly one disc has a nonzero winding number, which is $\pm1$. \Cref{lem:circle} with $d'=1$ and $r_i\ge\varepsilon\e^t$ gives \eqref{eq:Y}. If $\sum_i\abs{d_i}\ge2$, we apply \cref{lem:circle} with $d_i':=\min\{\abs{d_i},\e^t/1936\}$. Then $11\sqrt{\varepsilon d_i'/r_i}\le\frac{11}{44}=\frac14$ and $2\pi r_i^2\le\frac1{10}$, so that $Y(t)\ge2\pi\cdot0.65\sum_id_i'$. For $\e^t\ge K_0=2\cdot1936$, we have $\sum_id_i'\ge2$, and hence $Y(t)\ge2\pi$. This proves \eqref{eq:Y}.

The initial discs contain at least the energy $c_3M$. We add the energy that is collected between the times $t_0:=\log K_0$ and $t_1=\log\frac\ell{9M\varepsilon}\ge t_0$. Since $\int_{t_0}^{t_1}2\pi R(t)^2\dd t\le\pi R(t_1)^2\le C$, we obtain
\begin{equation}\label{eq:disc-energy}
\GL(u)\ge c_3M+2\pi(t_1-t_0)-C\ge c_3M-2\pi\log M+2\pi\log\frac\ell\varepsilon-C\ge2\pi\log\frac\ell\varepsilon-C,
\end{equation}
because $c_3M-2\pi\log M$ is bounded from below. This proves \eqref{eq:growth-result}. Note that all this energy is located in the final discs, whose total radius is $\ell/9$.

If $a\ge1$, then $\ell\ge\frac1N$, and \cref{prop:vortex} follows from \eqref{eq:growth-result}.

\subsubsection*{(e) Lattices with a short vector}

Let $a<1$. In this case, \eqref{eq:growth-result} is not sufficient, because $\log\frac\ell\varepsilon=\log\frac1{N\varepsilon}-\log\frac1a$. We show that the energy outside the discs is large. We rotate the coordinates such that $\lambda_1:=(a,0)\tp$ is a shortest vector of $\Lambda$, and we write $p=(x,y)\tp$. Then $(\ell,0)\tp\in\Lambda^\circ$, and the coordinate $y$ on $\mathbb T$ is a periodic variable with period $1/a$, because the area of $\mathbb T$ is $\frac1N=\ell\cdot\frac1a$.

Let $u_n$ be the row $n$ of $u$. Property (ii) with $\gamma=\lambda_1\in\Lambda$ says that $u_n(p+\lambda_1)=\pm\e^{\pi\ii\sy p{\lambda_1}}\e^{-2\pi\ii\sy{\lambda_1}{c_n}}u_n(p)$, where $\sy p{\lambda_1}=ay$. The covariant derivative in the direction $x$ is $\partial_x+\ii\pi y$. Hence, $F(x):=\e^{\ii\pi yx}u_n(x,y)$ satisfies $\abs{F'}=\abs{(\partial_x+\ii\pi y)u_n}$ and $F(x+a)=\e^{\ii\phi_n(y)}F(x)$ with $\phi_n(y)=2\pi ay+\mathrm{const}$. The frequencies in the Fourier expansion of $F$ are $(\phi_n(y)+2\pi k)/a$ with $k\in\Z$, and therefore
\begin{equation}\label{eq:row-energy}
\int_0^\ell\abs{(\partial_x+\ii\pi y)u_n}^2\,\dd x\ \ge\ \frac{\dist(\phi_n(y),2\pi\Z)^2}{a^2}\int_0^\ell\abs{u_n}^2\,\dd x .
\end{equation}
Here, we could replace the integrals over $[0,a]$ by integrals over $[0,\ell]$, since $\abs{u_n}^2$ and $\abs{\nabla_{\!A}u_n}^2$ have the period $\ell$ in $x$ by property (ii).

Let $Y_n$ be the set of all $y\in[0,\frac1a)$ with $\dist(\phi_n(y),2\pi\Z)\ge\frac\pi4$. Its measure is $\frac3{4a}$. The second part of the energy density satisfies $\norm{I-u^*u}_{\mathrm F}^2=\norm{I-uu^*}_{\mathrm F}^2\ge\sum_n(1-\abs{u_n}^2)^2$. Let $\varrho:=\max\{a,\varepsilon\}$. For $y\in Y_n$, the contribution of the row $n$ to the energy on the horizontal line at height $y$ is at least
\begin{equation}\label{eq:row-energy2}
\int_0^\ell\Big(\frac{\pi^2}{16\,\varrho^2}\abs{u_n}^2+\frac1{\varrho^2}\big(1-\abs{u_n}^2\big)^2\Big)\dd x\ \ge\ \frac{c\,\ell}{\varrho^2},
\end{equation}
since $\frac{\pi^2}{16}q+(1-q)^2$ has a positive minimum over $q\in[0,1]$. We distinguish three cases.

\emph{Case 1: $\varepsilon\ge a$.} Integration of \eqref{eq:row-energy2} over $y\in Y_n$ and summation over $n$ give $\GL(u)\ge N\cdot\frac3{4a}\cdot\frac{c\ell}{\varepsilon^2}=\frac{3c}{4\varepsilon^2}$, which is larger than $2\pi\log\frac1\varepsilon-C$.

\emph{Case 2: $\varepsilon<a$, and the growth process of part (d) was used.} The projection of the final discs onto the $y$-axis has a measure of at most $\frac{2\ell}9\le\frac1{4a}$. Outside of these discs, the rows contribute at least $N\cdot(\frac3{4a}-\frac1{4a})\cdot\frac{c\ell}{a^2}=\frac c{2a^2}$. Together with \eqref{eq:disc-energy},
\[
\GL(u)\ge2\pi\log\frac\ell\varepsilon+\frac c{2a^2}-C=2\pi\log\frac1{N\varepsilon}-2\pi\log\frac1a+\frac c{2a^2}-C\ge2\pi\log\frac1{N\varepsilon}-C .
\]

\emph{Case 3: $\varepsilon<a$, and the growth process was not used.} Then either $\varepsilon\ge\ell$, or $\GL(u)\ge c\,\ell/\varepsilon$ by part (c). In both cases, $\GL(u)\ge4\pi\log\frac\ell\varepsilon-C$. The rows also give $\GL(u)\ge N\cdot\frac3{4a}\cdot\frac{c\ell}{a^2}=\frac{3c}{4a^2}\ge4\pi\log\frac1a-C$. The average of these two bounds is \cref{prop:vortex}. \qed

\subsection{Conclusion}

\Cref{prop:reduction,prop:vortex} and \eqref{eq:reductions} give
\[
\frac1N\sum_{n=1}^N\dft_n\ \ge\ \frac s{2\pi}\Big(2\pi\log\frac1{N\varepsilon}-C\Big)-s^2-C_0s\ \ge\ s\Big(\frac12\log\frac1s-\log N-C\Big),
\]
where we used $\varepsilon^2\le s\le1$. This completes the proof of \cref{thm:price}(a). \qed

\begin{remark}\label{rem:N}
The proof gives slightly more. If the shortest vector of the lattice has length $a\ge1$ in isotropic coordinates, then $\log N$ can be replaced by $\log\frac Na$. For lattices that are not elongated, $a$ is of the order $\sqrt N$, and the loss in \eqref{eq:price-lower} is only $\frac12\log N$. In this case, at least of the order of $1/s$ different pulses are needed to avoid the logarithm.
\end{remark}

\section{Excess bandwidth: a place for the energy to go}\label{sec:excess}

Practical systems do not operate at the critical density of one symbol per unit area. A cyclic prefix, a guard band, or the roll-off of a filter makes the lattice slightly sparser. We say that a system with $N$ pulses per period has the \emph{excess bandwidth} $\delta>0$ if the covolume of its lattice is $(1+\delta)N$. The spectral efficiency is then reduced by the factor $1/(1+\delta)$. In this section, we explain why a small $\delta$ is so effective.

Let $\{\pi(\lambda)g_n:\lambda\in\Lambda,\ n\le N\}$ be an orthonormal system, not necessarily complete, and let $P$ be the orthogonal projection onto its closed span, which we call the \emph{signal space}. When the channel shifts the pulse $g_n$ by $z$, the lost energy splits into two parts:
\begin{equation}\label{eq:split}
1-\abs{A_{g_n}(z)}^2=\underbrace{\sum_{(\lambda,m)\neq(0,n)}\abs{\ip{\pi(z)g_n}{\pi(\lambda)g_m}}^2}_{\text{moves to other pulses}}+\underbrace{\norm{(I-P)\pi(z)g_n}^2}_{\text{leaves the signal space}} .
\end{equation}
Only the first part causes interference. The second part is a small loss of signal power, which is harmless. We call its average
\[
\mathsf L_w(g_n):=\int\norm{(I-P)\pi(z)g_n}^2\,\dd w(z)
\]
the \emph{leakage} of the pulse $g_n$. The following theorem shows that the leakage cannot be small if the pulses have finite spread.

\begin{theorem}[Leakage is at least $s$]\label{thm:leakage}
Let $\{\pi(\lambda)g_n:\lambda\in\Lambda,\ n\le N\}$ be an orthonormal system with $g_1,\dots,g_N\in\cD$, i.e., all pulses have finite time and frequency spread. For every spread law $w$,
\begin{equation}\label{eq:leakage}
\lim_{\epsilon\to0}\ \frac1{s_{w_\epsilon}}\cdot\frac1N\sum_{n=1}^N\mathsf L_{w_\epsilon}(g_n)\ \ge\ 1 .
\end{equation}
Equality holds for the orthonormalized Gaussian, i.e., for $N=1$, a lattice $\Lambda$ with covolume larger than one, and the pulse that is obtained from the matched Gaussian $\mu(S)\vphi$ by the symmetric orthonormalization of $\{\pi(\lambda)\mu(S)\vphi\}_{\lambda\in\Lambda}$.
\end{theorem}

\begin{proof}
Let $K_1:=-2\pi D$ and $K_2:=2\pi X$, so that $\pi(tz)=\e^{\ii t(z_1K_1+z_2K_2)}$. Let $Q:=I-P$. For $g\in\cD$, the difference quotients $\frac1\epsilon(\pi(\epsilon z)g-g)$ converge in $\Ltwo$ to $\ii(z_1K_1+z_2K_2)g$, and their norms are at most $C_g'\abs z$. Since $Qg_n=0$, dominated convergence gives
\begin{equation}\label{eq:leakage-limit}
\lim_{\epsilon\to0}\frac1{\epsilon^2}\cdot\frac1N\sum_{n=1}^N\mathsf L_{w_\epsilon}(g_n)=\Tr(\Sigma_w\Real M),\qquad M_{jk}:=\frac1N\sum_{n=1}^N\ip{QK_jg_n}{QK_kg_n}.
\end{equation}
The $2\times2$ matrix $M$ is Hermitian and positive semidefinite. We compute the imaginary part of $M_{12}$.

By \eqref{eq:CCR}, $\pi(-\lambda)K_j\pi(\lambda)=K_j+c_j(\lambda)$ with real numbers $c_j(\lambda)$ that vanish for $\lambda=0$. The coefficients $a_j(n;m,\lambda):=\ip{K_jg_n}{\pi(\lambda)g_m}$ therefore satisfy
\begin{align*}
a_j(n;m,\lambda)&=\ip{g_n}{K_j\pi(\lambda)g_m}=\ip{g_n}{\pi(\lambda)K_jg_m}+c_j(\lambda)\ip{g_n}{\pi(\lambda)g_m}\\
&=\ip{\pi(-\lambda)g_n}{K_jg_m}=\overline{a_j(m;n,-\lambda)},
\end{align*}
where the term with $c_j(\lambda)$ vanishes because of orthonormality. Hence, the sum
\[
\sum_{n=1}^N\ip{PK_1g_n}{PK_2g_n}=\sum_{n,m,\lambda}a_1(n;m,\lambda)\,\overline{a_2(n;m,\lambda)}
\]
is equal to its own complex conjugate, as the substitution $(n,m,\lambda)\to(m,n,-\lambda)$ shows. It is real. On the other hand, the commutator $XD-DX=\frac\ii{2\pi}$ gives $\Imag\ip{K_1g}{K_2g}=-\pi$ for every $g\in\cD$. We subtract the two and obtain $\Imag M_{12}=-\pi$.

Since $M$ is positive semidefinite, $M_{11}M_{22}\ge\abs{M_{12}}^2=(\Real M_{12})^2+\pi^2$, that is, $\det(\Real M)\ge\pi^2$. As in the proof of \cref{thm:second-order}(d),
\[
\Tr(\Sigma_w\Real M)\ge2\sqrt{\det\Sigma_w}\,\sqrt{\det(\Real M)}\ge2\pi\sqrt{\det\Sigma_w}=s_w ,
\]
which proves \eqref{eq:leakage}. For the case of equality, we can assume that $S=I$ and $\Sigma_w=\sigma^2I$. The system $\{\pi(\lambda)\vphi\}_{\lambda\in\Lambda}$ is a Riesz sequence \cite{Lyubarskii1992,SeipWallsten1992}, and its symmetric orthonormalization is generated by $h=\Theta\vphi$, where $\Theta=\sum_\lambda\theta_\lambda\pi(\lambda)$ has rapidly decreasing coefficients \cite{GrochenigLeinert2004}. The Gaussian satisfies $(K_2-\ii K_1)\vphi=2\pi(X+\ii D)\vphi=0$. The commutator of $K_2-\ii K_1$ with $\Theta$ is again a series of this type. Hence, $(K_2-\ii K_1)h$ belongs to the signal space, so $QK_2h=\ii QK_1h$. This gives $M_{11}=M_{22}$ and $M_{12}=-\ii M_{11}$, and thus $M_{11}=\pi$, $\Real M=\pi I$, and $\Tr(\Sigma_w\Real M)=2\pi\sigma^2=s_w$.
\end{proof}

\Cref{thm:leakage} has a simple interpretation. By the uncertainty principle, every pulse loses at least the energy $s$. The theorem says that, in a lattice-structured system of pulses with finite spread, this unavoidable amount leaves the signal space, on average over the pulses and to first order. If there is excess bandwidth, the energy $s$ has a place to go. If there is no excess bandwidth, then $P=I$ and the leakage is zero, which contradicts \eqref{eq:leakage}. Hence, the pulses cannot all have finite spread. This is the Balian-Low theorem for orthonormal bases, and we have just proved it for any number of pulses per period. At critical density, the energy $s$ cannot leave. It becomes interference, and \cref{thm:price} says that it is multiplied by $\frac12\log\frac1s$. We note that Caragea et al.\ \cite{Caragea2021} proved lower bounds for $\norm{(I-P)\pi(z)g}$ that hold for single shifts $z$; the point of \cref{thm:leakage} is the sharp constant for the average.

\begin{figure}[t]
\centering
\begin{minipage}[t]{0.49\textwidth}
\centering
\begin{tikzpicture}
\begin{axis}[width=\textwidth,height=0.8\textwidth,xmin=0,xmax=0.42,ymin=0,ymax=2.2,
 xlabel={excess bandwidth $\delta$},ylabel={energy$\,/\,s$},grid=major,grid style={gray!20},
 xtick={0,0.1,0.2,0.3,0.4},xticklabels={$0$,$10\%$,$20\%$,$30\%$,$40\%$},
 label style={font=\small},tick label style={font=\small},
 legend style={font=\footnotesize,draw=none,fill=white,at={(0.97,0.97)},anchor=north east},legend cell align=left]
\addplot[blue!70!black,thick,mark=*,mark size=1.3pt] coordinates {(0.0200,1.2501) (0.0256,1.1347) (0.0323,1.0298) (0.0408,0.9244) (0.0513,0.8247) (0.0645,0.7273) (0.0811,0.6337) (0.1026,0.5416) (0.1290,0.4564) (0.1613,0.3789) (0.2045,0.3030) (0.2558,0.2387) (0.3200,0.1819) (0.4048,0.1320)};
\addlegendentry{interference}
\addplot[black,dashed,thick,domain=0:0.42,samples=2] {1};
\addlegendentry{leakage}
\addplot[gray,densely dotted,thick,domain=0.003:0.12,samples=60] {0.5*ln(1/x)-0.74};
\addlegendentry{$\frac12\log\frac1\delta-0.74$}
\end{axis}
\end{tikzpicture}\\[2pt]
{\small (a) Where the lost energy goes ($s\to0$)}
\end{minipage}\hfill
\begin{minipage}[t]{0.49\textwidth}
\centering
\begin{tikzpicture}
\begin{axis}[width=\textwidth,height=0.8\textwidth,xmin=-0.012,xmax=0.42,ymin=4,ymax=14,
 xlabel={excess bandwidth $\delta$},ylabel={bit/s/Hz},grid=major,grid style={gray!20},
 xtick={0,0.1,0.2,0.3,0.4},xticklabels={$0$,$10\%$,$20\%$,$30\%$,$40\%$},
 label style={font=\small},tick label style={font=\small},
 legend style={font=\footnotesize,draw=none,fill=none}]
\addplot[blue!70!black,thick] coordinates {(0.0200,12.708) (0.0256,12.775) (0.0323,12.828) (0.0408,12.874) (0.0513,12.902) (0.0645,12.913) (0.0811,12.898) (0.1026,12.852) (0.1290,12.770) (0.1613,12.647) (0.2045,12.461) (0.2558,12.227) (0.3200,11.928) (0.4048,11.539)};
\addplot[blue!70!black,only marks,mark=*,mark size=1.8pt] coordinates {(0,10.954)};
\node[font=\footnotesize,anchor=south] at (axis cs:0.30,12.05) {$s=10^{-4}$};
\addplot[red!70!black,thick] coordinates {(0.0200,9.423) (0.0256,9.512) (0.0323,9.589) (0.0408,9.663) (0.0513,9.725) (0.0645,9.777) (0.0811,9.812) (0.1026,9.828) (0.1290,9.817) (0.1613,9.776) (0.2045,9.694) (0.2558,9.573) (0.3200,9.404) (0.4048,9.167)};
\addplot[red!70!black,only marks,mark=square*,mark size=1.8pt] coordinates {(0,8.007)};
\node[font=\footnotesize,anchor=south] at (axis cs:0.30,9.5) {$s=10^{-3}$};
\addplot[black,thick] coordinates {(0.0200,6.020) (0.0256,6.130) (0.0323,6.233) (0.0408,6.340) (0.0513,6.441) (0.0645,6.540) (0.0811,6.631) (0.1026,6.713) (0.1290,6.780) (0.1613,6.827) (0.2045,6.853) (0.2558,6.850) (0.3200,6.815) (0.4048,6.735)};
\addplot[black,only marks,mark=triangle*,mark size=2.2pt] coordinates {(0,5.200)};
\node[font=\footnotesize,anchor=south] at (axis cs:0.30,6.85) {$s=10^{-2}$};
\end{axis}
\end{tikzpicture}\\[2pt]
{\small (b) High-SNR spectral efficiency}
\end{minipage}
\caption{The effect of excess bandwidth for the orthonormalized Gaussian on a square lattice, isotropic Gaussian law. (a) The leakage is equal to $s$, as \cref{thm:leakage} predicts. The interference drops quickly when $\delta$ grows. (b) The spectral efficiency $\frac1{1+\delta}\log_2(1+\mathrm{SIR})$ without noise. The curves start at $\delta=2\%$. The markers at $\delta=0$ show the Zak-normalized Gaussian, i.e., the critical density.}\label{fig:excess}
\end{figure}
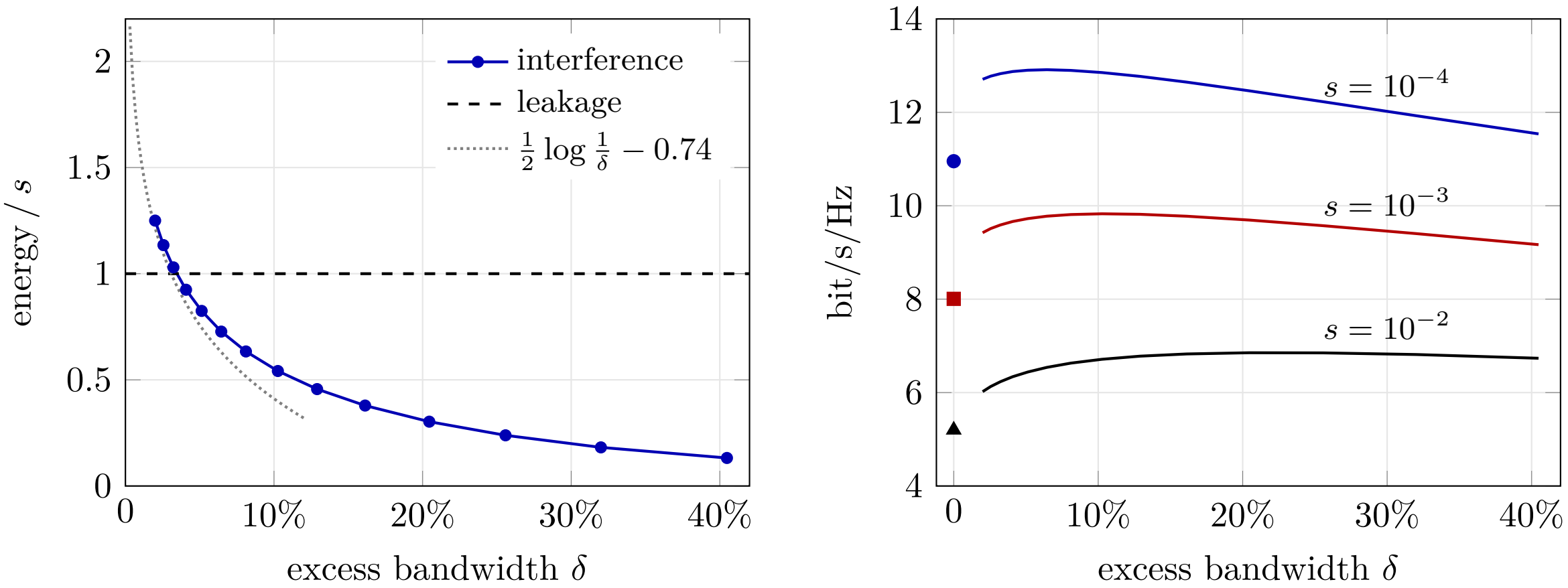

\Cref{fig:excess}(a) shows the two parts of the lost energy for the orthonormalized Gaussian on a square lattice. The leakage is $s$ for every $\delta$. The interference decreases quickly. Numerically, it follows $s(\frac12\log\frac1\delta-0.74)$ for small $\delta$. This is the same law as in \cref{thm:price}, with $\delta$ in the place of $s$. Heuristically, the excess bandwidth gives the vortex a core of area $\delta$, inside of which the phase does not have to turn. For $\delta=6.5\%$, the interference is $0.73\,s$, compared with $5.0\,s$ at critical density for $s=10^{-4}$.

\Cref{fig:excess}(b) shows what this means for the spectral efficiency. Excess bandwidth costs the factor $1/(1+\delta)$, but it reduces the interference. When the SIR limits the performance, the best choice is $\delta\approx6\%$ for $s=10^{-4}$, $\delta\approx10\%$ for $s=10^{-3}$, and $\delta\approx20\%$ for $s=10^{-2}$. The gain compared with critical density is about $2$\,bit/s/Hz for the smallest spread. These values are close to the overhead that is common in practice; for example, the cyclic prefix of 4G and 5G systems has an overhead of about $7\%$. The cyclic prefix is used for other reasons, but our analysis suggests that an overhead of this size is reasonable for every lattice-structured system with a simple receiver.

\section{Numerical results}\label{sec:numerics}

We illustrate the results for the isotropic Gaussian law with covariance matrix $\sigma^2I$ and $s=2\pi\sigma^2$. By \eqref{eq:covariance}, this covers all Gaussian laws if the lattice is matched to the channel.

\begin{table}[t]
\centering
\caption{Deficit divided by $s$, and SIR in dB. The first two columns show the limits for a single pulse and for orthonormal bases without lattice structure. The columns ``square'' and ``hexagonal'' show the Zak-normalized Gaussian, and the formula is $\frac12\log\frac1s+\kappa$ from \cref{thm:geometry} for the square lattice. ``Rect.'' is OFDM without cyclic prefix and with the best symbol length.}\label{tab:numerics}
\small
\setlength{\tabcolsep}{4.2pt}
\begin{tabular}{@{}r|cc|ccc|c|ccc@{}}
\toprule
& \multicolumn{6}{c|}{Deficit$\,/\,s$} & \multicolumn{3}{c}{SIR [dB]}\\
$s$ & one pulse & ON basis & square & formula & hexagonal & rect. & limit $1/s$ & square & rect.\\
\midrule
$10^{-1}$ & $0.909$ & $\le1$ & $1.556$ & $1.588$ & $1.546$ & $2.053$ & $10.0$ & $7.4$ & $5.9$\\
$3\cdot10^{-2}$ & $0.971$ & $\le1$ & $2.160$ & $2.190$ & $2.150$ & $3.353$ & $15.2$ & $11.6$ & $9.5$\\
$10^{-2}$ & $0.990$ & $\le1$ & $2.720$ & $2.739$ & $2.710$ & $5.034$ & $20.0$ & $15.5$ & $12.8$\\
$3\cdot10^{-3}$ & $0.997$ & $\le1$ & $3.332$ & $3.341$ & $3.321$ & $7.680$ & $25.2$ & $20.0$ & $16.3$\\
$10^{-3}$ & $0.999$ & $\le1$ & $3.886$ & $3.891$ & $3.875$ & $11.18$ & $30.0$ & $24.1$ & $19.5$\\
$3\cdot10^{-4}$ & $1.000$ & $\le1$ & $4.491$ & $4.493$ & $4.480$ & $16.78$ & $35.2$ & $28.7$ & $23.0$\\
$10^{-4}$ & $1.000$ & $\le1$ & $5.041$ & $5.042$ & $5.030$ & $24.24$ & $40.0$ & $33.0$ & $26.1$\\
\bottomrule
\end{tabular}
\end{table}

\begin{figure}[t]
\centering
\begin{tikzpicture}
\begin{loglogaxis}[
  width=0.84\textwidth, height=0.52\textwidth,
  xlabel={normalized spread $s$},
  ylabel={deficit $/\,s$},
  xmin=7e-5, xmax=1.5e-1, ymin=0.7, ymax=45,
  x dir=reverse,
  grid=major, grid style={gray!25},
  legend cell align=left,
  legend columns=2,
  legend style={font=\footnotesize, at={(0.5,-0.2)}, anchor=north, draw=none,
    /tikz/every even column/.append style={column sep=1.2em}},
]
\addplot[black, thick, variable=\t, domain=-4.15:-0.83, samples=60] ({10^\t},{1/(1+10^\t)});
\addlegendentry{one pulse, $1/(1+s)$}
\addplot[black, thick, dashed, variable=\t, domain=-4.15:-0.83, samples=2] ({10^\t},{1});
\addlegendentry{orthonormal bases (\cref{thm:bourgain})}
\addplot[blue!70!black, mark=*, only marks, mark size=1.8pt] coordinates {
 (1e-1,1.5555) (3e-2,2.1604) (1e-2,2.7203) (3e-3,3.3315) (1e-3,3.8858) (3e-4,4.4905) (1e-4,5.0409)};
\addlegendentry{Zak-normalized Gaussian, square lattice}
\addplot[blue!70!black, variable=\t, domain=-4.15:-0.83, samples=60] ({10^\t},{0.5*ln(10^(-\t))+0.4367});
\addlegendentry{$\frac12\log\frac1s+0.4367$ (\cref{thm:geometry})}
\addplot[red!70!black, mark=square*, only marks, mark size=1.8pt] coordinates {
 (1e-1,2.053) (3e-2,3.353) (1e-2,5.034) (3e-3,7.680) (1e-3,11.178) (3e-4,16.775) (1e-4,24.242)};
\addlegendentry{rectangular pulse, best symbol length}
\addplot[red!70!black, variable=\t, domain=-4.15:-0.83, samples=60] ({10^\t},{(9/(2*pi))^(1/3)*10^(-\t/3)});
\addlegendentry{$(9/2\pi)^{1/3}s^{-1/3}$ (\cref{prop:rect})}
\end{loglogaxis}
\end{tikzpicture}
\caption{Deficit divided by $s$ as a function of the normalized spread. Without lattice structure, the ratio stays below one. With lattice structure, the best possible ratio grows like $\frac12\log\frac1s$. For rectangular pulses, it grows like $s^{-1/3}$.}\label{fig:numerics}
\end{figure}
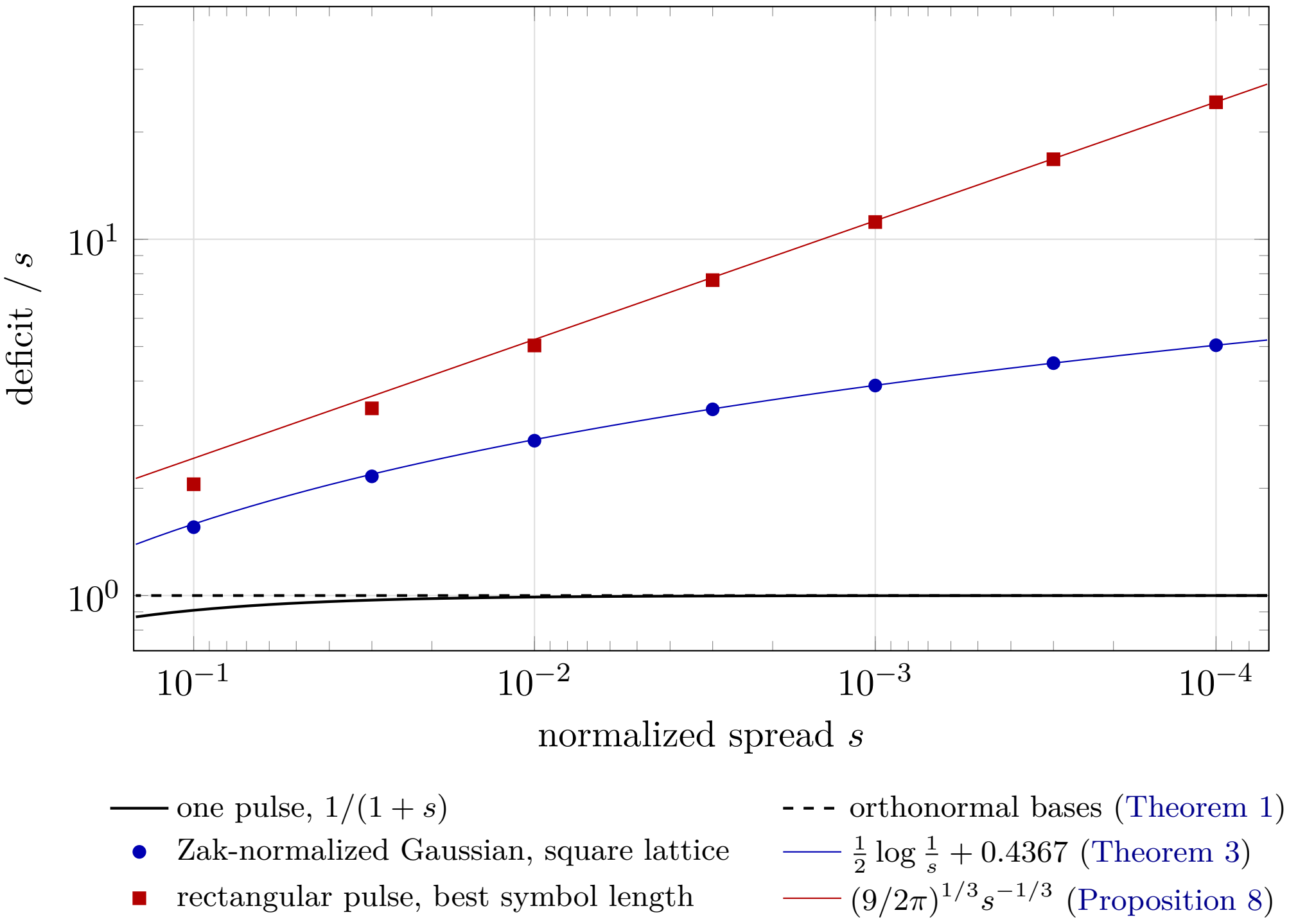

\Cref{tab:numerics,fig:numerics} compare the deficits. The closed-form expression of \cref{thm:geometry} is accurate to about $2\%$ for $s=0.1$ and to $0.02\%$ for $s=10^{-4}$. The hexagonal lattice improves the deficit by $0.01s$ for all considered values of $s$. In terms of SIR, the lattice price is $7$\,dB at $s=10^{-4}$, and rectangular pulses lose another $7$\,dB. The gap to the limit keeps growing when $s$ decreases.

\emph{Can the Zak-normalized Gaussian be improved?} \Cref{thm:price} only determines its deficit up to a constant times $s$. We therefore searched numerically for better pulses. In the Zak domain, the problem is to maximize the quadratic form $\ip{TF}{F}$ over all functions with $\abs F=1$, where $T$ is the smoothing operator from the proof of \cref{lem:spectral}. The iteration $F\mapsto TF/\abs{TF}$ never decreases this quantity. Starting from the Zak-normalized Gaussian on the square lattice, it improved the deficit by a relative amount of less than $4\cdot10^{-6}$ for all tested values $10^{-2}\le s\le1$. Starting from random phases, it converged to the same value for $s=3\cdot10^{-2}$ and $s=10^{-2}$. The same method, with a polar decomposition in place of the normalization, applies to several pulses per period. With $N=2$ and $N=4$ pulses at $s=10^{-2}$, and with different arrangements of the pulses in the period, we found the values $2.750$ and $2.742$ for the ratio of the average deficit to $s$, in comparison with $2.752$ for one pulse on the square lattice.\footnote{These three numbers refer to $2(1-\ip{TF}F)/s$, which differs from the ratio $\dft/s$ in \cref{tab:numerics} by a term of the order $s\log^2s$.} The small improvement is the effect of a more hexagonal arrangement. These experiments support the conjecture that the Zak-normalized Gaussian on the hexagonal lattice is asymptotically optimal, including the term of order $s$.

\emph{Methods.} The deficits in \cref{tab:numerics} are computed in the Zak domain with the midpoint rule on an $M\times M$ grid with $M\approx8/\sigma$ points in each direction, and the ambiguity function is evaluated on the grid points with $\abs\tau,\abs\nu\le6\sigma$. Doubling $M$ changes the results by less than $2\cdot10^{-5}$ in relative terms. For rectangular pulses, we use \eqref{eq:AF-rect} with adaptive quadrature and minimize over $T$. For \cref{fig:excess}, we use a finite model with cyclic time-frequency shifts on $\C^L$ and $800\le L\le2550$. The Gaussian system is orthonormalized with an eigenvalue decomposition of its Gram matrix, and the averages over the shift use Gauss-Hermite quadrature.

\section{Conclusions and open problems}\label{sec:conclusion}

We have determined what the uncertainty principle, orthogonality, and lattice structure cost in a doubly dispersive channel with normalized spread $s$. The uncertainty principle costs the fraction $s$ of the energy of every pulse. Orthogonality costs nothing extra to first order. Lattice structure multiplies the loss by $\frac12\log\frac1s$, and this factor is sharp. It does not depend on the shape of the lattice, and it cannot be avoided with a moderate number of different pulses. The reason is topological: the lattice forces a vortex into the Zak transform.

For the design of waveforms, we draw three conclusions. First, one should not try to fill the signal space completely with a lattice-structured waveform. In our numerical results, a few percent of excess bandwidth remove most of the interference, because the unavoidable energy loss then leaves the signal space. Second, the lattice should be matched to the ratio of the delay and Doppler spreads, but its finer geometry is a minor issue. Third, the logarithmic loss at critical density is not a law of nature. It can only be avoided with waveforms that are not periodic in the time-frequency plane, or whose period contains many different pulses. We close with open problems.

\begin{problem}[The constant term]
Is the Zak-normalized Gaussian on the hexagonal lattice optimal up to $o(s)$ among all orthonormal Gabor bases? Our numerical results support this. A proof requires a better understanding of the core of the vortex, i.e., of the region where the phase changes over distances of the order $\sqrt s$.
\end{problem}

\begin{problem}[Many pulses per period]
\Cref{thm:price} shows that at least of the order of $s^{-1/2}$ pulses per period are needed for a deficit of the order $s$, or $s^{-1}$ pulses for lattices that are not elongated (\cref{rem:N}). Are these numbers also sufficient? Bourgain's construction uses the unbounded time-frequency plane in an essential way, so a new idea is needed for a bounded period.
\end{problem}

\begin{problem}[Excess bandwidth]
What is the smallest interference of a lattice-structured orthonormal system with excess bandwidth $\delta$? The orthonormalized Gaussian has the smallest possible leakage, but this is not a useful property. A system with a larger leakage and a smaller interference would be better, and it is not known how much can be gained.
\end{problem}

\begin{problem}[Finite block length]
In a finite model with $L$ time-frequency degrees of freedom, the logarithm is cut off when $sL\approx1$. For one pulse and a square lattice, the leading constant was found by Park \cite{Park2026}. It would be interesting to combine finite length, general lattices, and a random channel, since this is the setting of short packets.
\end{problem}

\begin{problem}[Different transmit and receive pulses]
\Cref{prop:benchmark} allows different pulses at the transmitter and the receiver, but our results on bases do not. Biorthogonal systems obey the same Balian-Low theorem, and their pulses can also be amplified by the noise. A sharp version of \cref{thm:price} for such systems would complete the picture.
\end{problem}

\appendix
\section{Proofs for Sections \ref{sec:problem} and \ref{sec:tools}}\label{app:prelim}

\subsection{Random data as a radar waveform}

\begin{proof}[Proof of \cref{prop:sensing}]
Let $b_{kl}:=\ip{g_k}{\pi(z)g_l}$. Then $A_x(z)=\sum_{k,l}s_k\overline{s_l}\,b_{kl}$. For independent symbols with $\E s_k=\E s_k^2=0$, the fourth moment $\E[s_k\overline{s_l}\,\overline{s_{k'}}s_{l'}]$ is equal to $\kappa$ if all indices coincide, to $1$ if $k=l\ne k'=l'$ or $k=k'\ne l=l'$, and to $0$ otherwise. Therefore,
\[
\E\abs{A_x(z)}^2=\Big|\sum_kb_{kk}\Big|^2+\sum_{k,l}\abs{b_{kl}}^2+(\kappa-2)\sum_k\abs{b_{kk}}^2 .
\]
This is the first claim, because $\sum_kb_{kk}=\overline{\Tr(P\pi(z))}$, $\sum_{k,l}\abs{b_{kl}}^2=\norm{P\pi(z)P}_\HS^2$, and $b_{kk}=A_{g_k}(z)$. Averaging over $w$, the sum over $k\ne l$ of $\abs{b_{kl}}^2$ becomes $\mathsf I$ and the sum of $\abs{b_{kk}}^2$ becomes $\mathsf U$. Hence, the average of $\norm{P\pi P}_\HS^2$ is $\mathsf I+\mathsf U$, which depends only on $P$, and the average of the random part is $\mathsf I+\mathsf U+(\kappa-2)\mathsf U$.
\end{proof}

\subsection{Covariance matrix of a pulse}

\begin{proof}[Proof of \cref{lem:covariance}]
(a) The first statement is clear, since a shift changes only the mean time and the mean frequency. For the second statement, it is sufficient to consider generators of the group $\SL$. A dilation multiplies $X$ by $a$ and $D$ by $1/a$. The Fourier transform satisfies $X\cF=\cF D$ and $D\cF=-\cF X$, so it exchanges the two variances and changes the sign of $c$, which is the map $C_g\mapsto JC_gJ\tp$. For the chirp, $D(\e^{\ii\pi kt^2}g)=\e^{\ii\pi kt^2}(D+kX)g$, so $c$ is replaced by $c+k\sigma_t^2$ and $\sigma_f^2$ by $\sigma_f^2+2kc+k^2\sigma_t^2$, which is $C_g\mapsto SC_gS\tp$ for the corresponding shear.

(b) Choose a rotation $R\in\SL$ that diagonalizes $C_g$. By part (a), $\det C_g$ is the product of the time variance and the frequency variance of $\mu(R)g$. Heisenberg's inequality $\sigma_t\sigma_f\ge\frac1{4\pi}$ \cite{FollandSitaram1997} gives the bound. Equality holds in Heisenberg's inequality only for shifted and dilated copies of $\vphi$, multiplied by a constant phase factor.
\end{proof}

\subsection{The dual formula}

\begin{proof}[Proof of \cref{lem:dual}]
\emph{The Fourier transform of $\abs{A_g}^2$.} We claim that
\begin{equation}\label{eq:FT-A}
\int_{\R^2}\abs{A_g(z)}^2\,\e^{-2\pi\ii z\cdot\xi}\,\dd z=\abs{A_g(J\xi)}^2=p_g(\xi),\qquad\xi\in\R^2 .
\end{equation}
Let first $g$ be a Schwartz function. For fixed $\tau$, the function $\nu\mapsto A_g(\tau,\nu)$ is, up to the phase factor $\e^{\pi\ii\tau\nu}$, the Fourier transform of $t\mapsto g(t)\overline{g(t-\tau)}$. Fourier inversion gives
\[
\int_\R\abs{A_g(\tau,\nu)}^2\e^{-2\pi\ii\nu\xi_2}\,\dd\nu=\int_\R g(t)\overline{g(t-\tau)}\;\overline{g(t+\xi_2)}\,g(t+\xi_2-\tau)\,\dd t .
\]
We multiply by $\e^{-2\pi\ii\tau\xi_1}$, integrate over $\tau$, and substitute $t'=t-\tau$. The double integral factorizes into
\begin{align*}
\int g(t)\overline{g(t+\xi_2)}\,\e^{-2\pi\ii t\xi_1}\,\dd t\cdot\int\overline{g(t')}g(t'+\xi_2)\,\e^{2\pi\ii t'\xi_1}\,\dd t'
&=\Big|\int g(t)\overline{g(t+\xi_2)}\,\e^{-2\pi\ii t\xi_1}\,\dd t\Big|^2\\
&=\abs{A_g(-\xi_2,\xi_1)}^2 .
\end{align*}
Since $(-\xi_2,\xi_1)\tp=-J\xi$ and $\abs{A_g(-z)}=\abs{A_g(z)}$, this is \eqref{eq:FT-A}. For general $g$, we approximate by Schwartz functions. Both sides of \eqref{eq:FT-A} depend continuously on $g$, uniformly in $\xi$, by Moyal's identity.

\emph{The formula for the deficit.} The function $\abs{A_g}^2$ is continuous and even, and its Fourier transform $p_g$ is integrable. By Fourier inversion, $\abs{A_g(z)}^2=\int p_g(\xi)\cos(2\pi z\cdot\xi)\,\dd\xi$. We integrate with respect to $w$ and use $\int p_g=1$.

\emph{Second moments.} By Plancherel's theorem in the variable $\nu$,
\[
\int_\R\abs{A_g(\tau,\nu)}^2\,\dd\nu=\int_\R\abs{g(t)}^2\abs{g(t-\tau)}^2\,\dd t .
\]
This is the density of $T_1-T_2$, where $T_1$ and $T_2$ are independent random variables with density $\abs g^2$. Hence, $\int\tau^2\abs{A_g}^2\dd z=\E(T_1-T_2)^2$, which is equal to $2\sigma_t^2$ if $T_1$ has a finite second moment and infinite otherwise. The Fourier transform exchanges the roles of $\tau$ and $\nu$, so $\int\nu^2\abs{A_g}^2\dd z=2\sigma_f^2$ or infinite. For $g\in\cD$, we apply the second identity to the chirped pulse $\e^{\ii\pi kt^2}g$ and use \cref{lem:metaplectic,lem:covariance}(a). Comparing the terms that are linear in $k$ gives $\int\tau\nu\abs{A_g}^2\dd z=2c$. Together, $\int zz\tp\abs{A_g(z)}^2\dd z=2C_g$. The substitution $z=J\xi$ gives $\int\xi\xi\tp p_g(\xi)\,\dd\xi=2J\tp C_gJ=2\adj(C_g)$, and $\int\abs\xi^2p_g\,\dd\xi=\infty$ if $g\notin\cD$.
\end{proof}

\section{The Zak-normalized Gaussian}\label{app:zng}

In this appendix, we prove \cref{thm:geometry} and the upper bound in \cref{thm:price}. By \eqref{eq:covariance}, we can assume that $\Sigma_w=\sigma^2I$ with $\sigma^2=\frac s{2\pi}$. Then $\Lambda$ is a lattice with covolume one, and $g_\Lambda$ is obtained by normalizing the Zak transform of $\vphi$. We use the function $\cX$ from \cref{lem:matrix-zak} with $N=1$, and we write
\[
\Phi:=\cX\vphi,\qquad F:=\cX g_\Lambda=\frac\Phi{\abs\Phi},\qquad G:=\log\abs\Phi .
\]

\subsection{The vortex of the Zak-normalized Gaussian}\label{subsec:zng-vortex}

The Gaussian satisfies $(X+\ii D)\vphi=0$. By \cref{lem:matrix-zak}(a) and \eqref{eq:covariant}, the operators $2\pi X$ and $-2\pi D$ act on $\cX\vphi$ as $\ii\,\partial_{A,2}$ and $\ii\,\partial_{A,1}$, where $\partial_{A,j}=\partial_j-\ii A_j$. Hence,
\begin{equation}\label{eq:CR}
(\partial_{A,1}+\ii\,\partial_{A,2})\Phi=0 .
\end{equation}
With $\zeta=p_1+\ii p_2$, this means that $\Phi(p)=\e^{-\pi\abs\zeta^2/2}\Phi_0(\zeta)$ with an entire function $\Phi_0$. The zeros of $\Phi$ are therefore isolated, and each of them has a positive winding number, equal to its multiplicity. By \eqref{eq:total-degree}, the winding numbers in one period add up to one. Consequently, $\Phi$ has exactly one zero $p_0$ in each period, and it is simple. This has three consequences.

First, near $p_0$ we can write
\begin{equation}\label{eq:local-form}
F(p)=\e^{\ii\theta(p-p_0)}\,\e^{\ii\chi(p)},
\end{equation}
where $\theta(p)$ is the polar angle of $p$ and $\chi$ is smooth. Second, away from the zeros, we insert $\Phi=\e^GF$ into \eqref{eq:CR}. Since $\abs F=1$, we have $\nabla_{\!A}F=\ii jF$ with a real vector field $j$, and \eqref{eq:CR} becomes $j=(-\partial_2G,\partial_1G)\tp$. Hence,
\begin{equation}\label{eq:current}
\abs{\nabla_{\!A}F}^2=\abs{\nabla G}^2 .
\end{equation}
Third, $G$ is $\Lambda$-periodic, and it satisfies $\Delta G=2\pi\sum_{\lambda\in\Lambda}\delta_{p_0+\lambda}-2\pi$.

The last property determines $G$ up to a constant. We need the \emph{renormalized energy}
\[
W:=\lim_{\varrho\to0}\Big(\int_{(\R^2/\Lambda)\setminus B_\varrho(p_0)}\abs{\nabla G}^2\,\dd p-2\pi\log\frac1\varrho\Big).
\]

\begin{lemma}\label{lem:renormalized}
If the lattice $\Lambda$ has the shape $\mathsf m$, then $W=-2\pi\log\big(2\pi\sqrt{\Imag\mathsf m}\,\abs{\eta(\mathsf m)}^2\big)$.
\end{lemma}

\begin{proof}
Let $h:=\lim_{p\to p_0}(G(p)-\log\abs{p-p_0})$. Green's formula on the complement of the disc $B_\varrho(p_0)$, where $\Delta G=-2\pi$, gives
\[
\int\abs{\nabla G}^2=2\pi\int G-\oint_{\partial B_\varrho}G\,\partial_rG\,\dd\ell=2\pi\int_{\R^2/\Lambda}G\,\dd p-2\pi(\log\varrho+h)+o(1),
\]
and therefore $W=2\pi\big(\int G-h\big)$. This does not change if a constant is added to $G$, so we can use an explicit solution. After a rotation, the time-frequency plane has the complex coordinate $\zeta=(\Imag\mathsf m)^{-1/2}z$ in which $\Lambda$ corresponds to $z\in\Z+\mathsf m\Z$. Let $\vartheta_1$ be the Jacobi theta function
\[
\vartheta_1(z)=2q^{1/4}\sin(\pi z)\prod_{n\ge1}(1-q^{2n})(1-q^{2n}\e^{2\pi\ii z})(1-q^{2n}\e^{-2\pi\ii z}),\qquad q=\e^{\pi\ii\mathsf m}.
\]
Then $G=\log\abs{\vartheta_1(z)}-\pi(\Imag z)^2/\Imag\mathsf m$ is periodic with respect to $\Z+\mathsf m\Z$ and has a logarithmic singularity at $z=0$. To compute its mean, let $z=x+y\mathsf m$ with $x,y\in[0,1)$. For fixed $y$, we use $\int_0^1\log\abs{1-\e^{2\pi\ii x}b}\,\dd x=0$ for $\abs b\le1$. This gives $\int_0^1\log\abs{\vartheta_1}\,\dd x=\pi y\Imag\mathsf m-\frac\pi4\Imag\mathsf m+\log\prod_n\abs{1-q^{2n}}$. Subtracting $\pi y^2\Imag\mathsf m$ and integrating over $y$, we get
\[
\int_{\R^2/\Lambda}G\,\dd p=\Big(\frac\pi6-\frac\pi4\Big)\Imag\mathsf m+\log\prod_{n\ge1}\abs{1-q^{2n}}=\log\abs{\eta(\mathsf m)} .
\]
Since $\vartheta_1'(0)=2\pi\eta(\mathsf m)^3$ and $\abs z=(\Imag\mathsf m)^{1/2}\abs{p-p_0}$, we have $h=\log\big(2\pi\abs{\eta(\mathsf m)}^3\sqrt{\Imag\mathsf m}\big)$. The difference is $\int G-h=-\log\big(2\pi\sqrt{\Imag\mathsf m}\,\abs{\eta(\mathsf m)}^2\big)$.
\end{proof}

\subsection{The core of the vortex}

\begin{lemma}\label{lem:core}
Let $\theta(p)$ be the polar angle of $p\in\R^2$, and let $z$ be Gaussian with mean zero and covariance matrix $\sigma^2I$. If $\varrho/\sigma\to\infty$, then
\[
\frac1{\sigma^2}\int_{\abs p<\varrho}\E\abs{\e^{\ii\theta(p)}-\e^{\ii\theta(p-z)}}^2\,\dd p=2\pi\log\frac\varrho\sigma+\pi\big(\gamma_{\mathrm E}-1+3\log2\big)+o(1).
\]
\end{lemma}

\begin{proof}
By rotation invariance, $\E\,\e^{\ii\theta(p-z)}=\Psi(\abs p/\sigma)\,\e^{\ii\theta(p)}$ with a real function $\Psi$. Hence, the left side is equal to $4\pi\int_0^{\varrho/\sigma}(1-\Psi(t))\,t\,\dd t$. The function $\Psi$ is the mean of the cosine of the angle between a vector of length $t$ and its perturbation by a standard Gaussian vector. It has the closed form
\[
\Psi(t)=\sqrt{\frac\pi8}\;t\,\e^{-t^2/4}\Big(I_0\big(\tfrac{t^2}4\big)+I_1\big(\tfrac{t^2}4\big)\Big),
\]
where $I_0$ and $I_1$ are modified Bessel functions, and $1-\Psi(t)=\frac1{2t^2}+O(t^{-4})$ as $t\to\infty$. Consequently, $\int_0^T(1-\Psi(t))t\,\dd t=\frac12\log T+c_0+o(1)$ with a constant $c_0$, and we have to show that $c_0=\frac14(\gamma_{\mathrm E}-1+3\log2)$.

Consider $m(\delta):=\int_0^\infty(1-\Psi(t))\,t^{1-2\delta}\,\dd t$ for $0<\delta<1$. Integration by parts gives $m(\delta)=\frac1{4\delta}+c_0+o(1)$ as $\delta\to0$. On the other hand, the formula
\[
\int_0^\infty x^{\mu-1}\e^{-x}I_\nu(x)\,\dd x=\frac{\Gamma(\frac12-\mu)\,\Gamma(\mu+\nu)}{\sqrt\pi\,2^\mu\,\Gamma(1+\nu-\mu)}\qquad(-\nu<\mu<\tfrac12)
\]
from \cite[Sec.~10.43(iv)]{DLMF}, applied with $\mu=\frac32-\delta$, gives
\[
\int_0^\infty\Psi(t)\,t^{1-2\delta}\,\dd t=2^{-1-\delta}\,\frac{\Gamma(\delta-1)\,\Gamma(\frac32-\delta)}{\Gamma(\frac12+\delta)}\qquad(1<\delta<\tfrac32).
\]
Both $m(\delta)$ and the negative of this integral extend to the same meromorphic function of $\delta$, since $\int_0^1t^{1-2\delta}\dd t$ and $-\int_1^\infty t^{1-2\delta}\dd t$ have the same continuation. Hence, $m(\delta)=-2^{-1-\delta}\,\Gamma(\delta-1)\Gamma(\frac32-\delta)/\Gamma(\frac12+\delta)$ for $0<\delta<1$. We expand at $\delta=0$ with $\Gamma(\delta-1)=-\frac1\delta-(1-\gamma_{\mathrm E})+O(\delta)$ and the values $\psi(\frac12)=-\gamma_{\mathrm E}-2\log2$ and $\psi(\frac32)=2-\gamma_{\mathrm E}-2\log2$ of the digamma function. The result is $m(\delta)=\frac1{4\delta}+\frac14(\gamma_{\mathrm E}-1+3\log2)+O(\delta)$.
\end{proof}

\subsection{Proof of Theorem \ref{thm:geometry}}

The function $\vphi$ is even, so $\Phi(-p)=\Phi(p)$ and $F(-p)=F(p)$ by \eqref{eq:zak-sym}. Hence, $g_\Lambda$ is even, and $A(z):=A_{g_\Lambda}(z)$ is real. Therefore,
\begin{equation}\label{eq:deficit-split}
\dft_w(g_\Lambda)=\int2(1-A)\,\dd w-\int(1-A)^2\,\dd w .
\end{equation}
By \cref{lem:matrix-zak}(a), $2(1-A(z))=\norm{\pi(z)g_\Lambda-g_\Lambda}^2=\int_{\R^2/\Lambda}\abs{F-\mathcal T_zF}^2\,\dd p$. We show that
\begin{equation}\label{eq:core-expansion}
\int2(1-A)\,\dd w=\sigma^2\Big(2\pi\log\frac1\sigma+\pi(\gamma_{\mathrm E}-1+3\log2)+W+o(1)\Big).
\end{equation}

Fix a small $\varrho>0$. Outside the disc $B_\varrho(p_0)$, the function $F$ is smooth. The contribution of this region is $\int\int\abs{z\cdot\nabla_{\!A}F}^2\dd p\,\dd w(z)+o(\sigma^2)=\sigma^2\int\abs{\nabla G}^2\dd p+o(\sigma^2)$ by \eqref{eq:current}, where the integrals over $p$ are over the complement of the disc. Shifts with $\abs z>\varrho/2$ are negligible, because their probability is exponentially small in $1/\sigma^2$. By the definition of $W$, the contribution is $\sigma^2\big(2\pi\log\frac1\varrho+W+o_\varrho(1)\big)+o(\sigma^2)$, where $o_\varrho(1)\to0$ as $\varrho\to0$.

Inside the disc, we use \eqref{eq:local-form}. The factor $\e^{\ii\chi}$ and the phase factor in $\mathcal T_z$ change the phase of $\mathcal T_zF$ relative to $F$ by at most $C\abs z$. Since $\abs{\e^{\ii\theta(p)}-\e^{\ii\theta(p-z)}}\le2\abs z/\abs p$, this changes the integral of the squared difference over the disc by at most $C\int_{\abs p<\varrho}(\abs z^2/\abs p+\abs z^2)\,\dd p\le C\varrho\abs z^2$. By \cref{lem:core}, the contribution of the disc is $\sigma^2\big(2\pi\log\frac\varrho\sigma+\pi(\gamma_{\mathrm E}-1+3\log2)+o(1)+O(\varrho)\big)$. We add the two contributions, let $\sigma\to0$, and then let $\varrho\to0$. This proves \eqref{eq:core-expansion}.

The same estimates show that $1-A(z)\le C\abs z^2(1+\log_+\frac1{\abs z})$, so the last term in \eqref{eq:deficit-split} is $O(\sigma^4\log^2\sigma)=o(s)$. We insert $\sigma^2=\frac s{2\pi}$, $\log\frac1\sigma=\frac12\log\frac1s+\frac12\log(2\pi)$, and \cref{lem:renormalized}:
\[
\frac{\dft_w(g_\Lambda)}s=\frac12\log\frac1s+\frac{\log(2\pi)}2+\frac{\gamma_{\mathrm E}-1+3\log2}2-\log(2\pi)-\log\Big(\sqrt{\Imag\mathsf m}\,\abs{\eta(\mathsf m)}^2\Big)+o(1).
\]
The constants combine to $\frac12(\gamma_{\mathrm E}-1+\log\frac4\pi)$, which gives \eqref{eq:geometry}. The function $\sqrt{\Imag\mathsf m}\,\abs{\eta(\mathsf m)}^2$ is largest for the hexagonal lattice \cite{OsgoodPhillipsSarnak1988}. The numerical values follow from $\abs{\eta(\ii)}^2=0.5902$ and $\sqrt{\Imag\mathsf m}\,\abs{\eta(\mathsf m)}^2=0.5965$ for $\mathsf m=\e^{\ii\pi/3}$. \qed

\subsection{Decay of the pulse and proof of Theorem \ref{thm:price}(b)}

\begin{lemma}\label{lem:tail}
The system $\{\pi(\lambda)\vperp\}_{\lambda\in\Z^2}$ is an orthonormal basis of $\Ltwo$, and $\hat\vperp=\vperp$. There is a constant $C$ such that $\int_{\abs t\ge R}\abs{\vperp(t)}^2\,\dd t\le CR^{-2}$ for all $R\ge1$.
\end{lemma}

\begin{proof}
The first statement follows from \cref{lem:matrix-zak}(c) with $N=1$, since a set of $N$ orthonormal pulses for a lattice with covolume $N$ is always complete: every $f$ that is orthogonal to the system satisfies $\cX f\,\overline F=0$. The Poisson summation formula gives $\cZ\hat f(x,\omega)=\e^{2\pi\ii x\omega}\cZ f(-\omega,x)$. Since $\hat\vphi=\vphi$, normalization commutes with this rule, and $\cZ\hat\vperp=\cZ\vperp$.

Let $U:=\cZ\vphi$ and $F:=U/\abs U$ in the usual coordinates $(x,\omega)$. By \cref{subsec:zng-vortex}, $U$ has exactly one zero in the unit cell. It is located at $(\frac12,\frac12)$, because $\cZ\vphi(\frac12,\frac12)=\sum_k\vphi(\frac12-k)(-1)^k=0$. The zero is simple, that is, $\abs U\ge cr$ with $r:=\abs{(x,\omega)-(\frac12,\frac12)}$ on the unit square. Write $\xi_1:=x-\frac12$. Differentiating the phase of $U$ twice gives, on the unit square,
\[
\abs{\partial_\omega F}\le C\Big(\frac{\abs{\xi_1}}{r^2}+1\Big)\qquad\text{and}\qquad\abs{\partial_\omega^2F}\le\frac C{r^2}.
\]
The first bound uses that $F$ is equal to $\e^{\pm\ii\theta}$ times a smooth function near the zero, with the polar angle $\theta$ around it, and $\abs{\partial_\omega\theta}=\abs{\xi_1}/r^2$. We integrate over $\omega$ and obtain $\int_0^1\abs{\partial_\omega F}\dd\omega\le C$ and $\int_0^1\abs{\partial_\omega^2F}\dd\omega\le C/\abs{\xi_1}$ for $x\neq\frac12$.

The inversion formula for the Zak transform is $\vperp(x-k)=\int_0^1F(x,\omega)\e^{-2\pi\ii k\omega}\,\dd\omega$. Integration by parts, once and twice, gives
\[
\abs{\vperp(x-k)}\le\frac C{\abs k}\qquad\text{and}\qquad\abs{\vperp(x-k)}\le\frac C{k^2\abs{x-\frac12}}\qquad(k\neq0).
\]
Hence, for every integer $K\ge1$, we have $\sum_{\abs k\ge K}\abs{\vperp(x-k)}^2\le C\min\{\frac1K,\frac1{K^3(x-\frac12)^2}\}$. We integrate over $x\in[0,1]$ and split the integral at $\abs{x-\frac12}=\frac1K$. The result is at most $C/K^2$. Every $t$ with $\abs t\ge K+1$ is of the form $x-k$ with $x\in[0,1)$ and $\abs k\ge K$, which proves the claim.
\end{proof}

\begin{proof}[Proof of \cref{thm:price}(b)]
We assume that $\Sigma_w=\sigma^2I$ and that $\Lambda=\Z^2$. Let $\xi$ be a random vector with density $p_{\vperp}$, and let $Y:=\pi s\abs\xi^2$. By \cref{lem:dual} and $1-\cos x\le\min\{\frac{x^2}2,2\}$, we have $\dft_w(\vperp)\le\E\min\{Y,2\}$. For the Gaussian law with the same $\sigma$, the deficit is equal to $\E(1-\e^{-Y})$. By \cref{thm:geometry}, the difference between this deficit divided by $s$ and $\frac12\log\frac1s$ is a continuous function of $s\in(0,1]$ with a finite limit at $s=0$. It is therefore bounded, and
\begin{equation}\label{eq:gauss-upper}
\E(1-\e^{-Y})\le s\Big(\frac12\log\frac1s+C\Big)\qquad(0<s\le1).
\end{equation}
It remains to bound the difference. Since $\min\{Y,2\}-(1-\e^{-Y})$ is at most $\frac{Y^2}2$ for $Y\le1$ and at most $2$ for $Y>1$,
\[
\E\min\{Y,2\}-\E(1-\e^{-Y})\le\frac12\E[Y^2;Y\le1]+2\,\Prob(Y>1).
\]
The density $p_{\vperp}$ is a rotated version of $\abs{A_{\vperp}}^2$, whose marginals are the densities of $T_1-T_2$ with independent $T_1,T_2$ of density $\abs{\vperp}^2$, and the same for $\hat\vperp=\vperp$. \Cref{lem:tail} therefore gives $\Prob(\abs\xi>r)\le Cr^{-2}$, i.e., $\Prob(Y>y)\le Cs/y$. This implies $\Prob(Y>1)\le Cs$ and $\E[Y^2;Y\le1]\le\int_0^12y\,\Prob(Y>y)\,\dd y\le Cs$, and \eqref{eq:price-upper} follows.
\end{proof}

\section{Rectangular pulses: proof of Proposition \ref{prop:rect}}\label{app:rect}

Let $Z$ be a standard normal random variable, let $\kappa_1:=\E\abs Z=\sqrt{2/\pi}$, and write $(\tau,\nu)=\sigma(Z_1,Z_2)$ with independent standard normal variables $Z_1,Z_2$. We write $\dft(T):=\dft_w(g_T)$ for $T>0$, and we put $q:=\abs\tau/T$, $y:=\pi\nu T(1-q)$, and $\delta:=1-\abs{A_{g_T}(\tau,\nu)}^2$. By \eqref{eq:AF-rect}, $\delta=1-(1-q)^2\sinc^2y$ for $q<1$ and $\delta=1$ for $q\ge1$.

\emph{Elementary inequalities.} The Taylor bounds $1-\frac{x^2}2+\frac{x^4}{24}-\frac{x^6}{720}\le\cos x\le1-\frac{x^2}2+\frac{x^4}{24}$ with $x=2y$ give
\begin{equation}\label{eq:sinc}
1-\tfrac13y^2\le\sinc^2y\le1-\tfrac13y^2+\tfrac2{45}y^4\qquad(y\in\R).
\end{equation}
Moreover, $1-\sinc^2y\ge\frac29\min\{y^2,1\}$. For $\abs y\le1$, this follows from \eqref{eq:sinc}, and for $\abs y\ge1$ from $\sinc^2y\le\max\{\sin^21,\pi^{-2}\}<0.71$. These inequalities have the following consequences.
\begin{enumerate}[(P1)]
\item $\delta\le2q+\frac13\pi^2\nu^2T^2$ for all $(\tau,\nu)$.
\item $\delta\ge\min\{q,1\}$.
\item $\delta\ge(1-q)^2(1-\sinc^2y)\ge\frac1{18}\min\{\frac14\pi^2\nu^2T^2,1\}$ if $q\le\frac12$.
\item $\delta\ge2q-q^2+(1-q)^2\big(\frac13y^2-\frac2{45}y^4\big)$ if $q<1$.
\end{enumerate}

\emph{Upper bound.} By (P1), $\dft(T)\le V(T):=2\kappa_1\sigma/T+\frac13\pi^2\sigma^2T^2$. The minimum of $V$ is attained at $T^\star=\big(3\kappa_1/(\pi^2\sigma)\big)^{1/3}$, and it is equal to
\[
V_\star:=V(T^\star)=(18\pi)^{1/3}\sigma^{4/3}=\Big(\frac9{2\pi}\Big)^{1/3}s^{2/3}.
\]
Moreover, $V(T)/V_\star=\phi(T/T^\star)$ with the strictly convex function $\phi(x)=\frac2{3x}+\frac{x^2}3$, whose minimum is $\phi(1)=1$.

\emph{Lower bound.} Let $c_3:=\E[\abs Z;\abs Z\le1]$ and $c_4:=\E\min\{Z^2,1\}$. We fix constants $0<a_0<b_0$ with $c_3/a_0\ge2(18\pi)^{1/3}$ and $\frac{c_4}{36}\cdot\frac{\pi^2b_0^2}4\ge2(18\pi)^{1/3}$, and we let $\sigma$ be small.
\begin{enumerate}[(i)]
\item If $T\le\sigma$, then (P2) gives $\dft(T)\ge\Prob(\abs\tau\ge T)\ge\Prob(\abs Z\ge1)>0.3>2V_\star$.
\item If $\sigma<T\le a_0\sigma^{-1/3}$, then (P2) gives $\dft(T)\ge T^{-1}\E[\abs\tau;\abs\tau\le\sigma]=c_3\sigma/T\ge2V_\star$.
\item If $T\ge b_0\sigma^{-1/3}$, then (P3), the independence of $\tau$ and $\nu$, $\Prob(\abs\tau\le T/2)\ge\Prob(\abs Z\le1)\ge\frac12$, and $\min\{\lambda Z^2,1\}\ge\min\{\lambda,1\}\min\{Z^2,1\}$ give $\dft(T)\ge\frac{c_4}{36}\min\{\frac14\pi^2\sigma^2T^2,1\}\ge2V_\star$.
\item If $a_0\sigma^{-1/3}\le T\le b_0\sigma^{-1/3}$, we use (P4) for $q<1$ and drop the event $q\ge1$. Since $(1-q)^4\ge1-4q$ on $[0,1]$ and $\tau,\nu$ are independent,
\[
\dft(T)\ge\E\big[(2q-q^2)\ind_{q<1}\big]+\tfrac13\pi^2T^2\sigma^2\,\E\big[(1-4q)\ind_{q<1}\big]-\tfrac2{45}\pi^4T^4\,\E\nu^4\ \ge\ V(T)-\mathcal R(T),
\]
where $\mathcal R(T)=2\E[q\ind_{q\ge1}]+\E q^2+\frac13\pi^2T^2\sigma^2\big(4\E q+\Prob(q\ge1)\big)+\frac2{15}\pi^4T^4\sigma^4$. For these values of $T$, the terms $\E q^2=\sigma^2/T^2$, $T^2\sigma^2\E q=\kappa_1T\sigma^3$, and $T^4\sigma^4$ are all of the order $\sigma^{8/3}$, and the terms with $q\ge1$ are exponentially small. Hence, $\dft(T)\ge V(T)-K\sigma^{8/3}\ge V_\star-K\sigma^{8/3}$ with a constant $K$.
\end{enumerate}
The function $\dft(T)$ is continuous, so it attains its minimum, and by (i)-(iii) every minimizer $T_m$ lies in the range (iv). Thus, $V_\star-K\sigma^{8/3}\le\dft(T_m)\le V_\star$, i.e., $\min_T\dft(T)=V_\star(1+O(\sigma^{4/3}))=V_\star(1+O(s^{2/3}))$. Finally, $V(T_m)-V_\star\le\dft(T_m)+K\sigma^{8/3}-V_\star\le K\sigma^{8/3}$, so $\phi(T_m/T^\star)-1=O(\sigma^{4/3})$. Since $T_m/T^\star$ stays in a fixed compact interval and $\phi$ is strictly convex, $T_m/T^\star\to1$. \qed


\end{document}